\documentclass[utf8, final]{FrontiersinHarvard} %
\usepackage[onehalfspacing]{setspace}
\usepackage[acronym]{glossaries}
\usepackage{url}
\usepackage{hyperref}
\usepackage{lineno}
\usepackage{microtype}
\usepackage{subcaption}
\usepackage{amsmath}
\usepackage{amssymb}
\usepackage{natbib}
\usepackage{makecell}
\usepackage{subcaption}

\def\keyFont{\fontsize{8}{11}\helveticabold }
\def\firstAuthorLast{Joshi {et~al.}} 
\def\Authors{Yogesh C. Joshi\,$^{1,*}$, Prasanta Kumar Nayak\,$^{2}$, Jennita Rachel A\,$^{3}$, Abhay Pratap Yadav\,$^{4}$}
\def\Address{$^{1}$ Aryabhatta Research Institute of Observational Sciences, Nainital - 263001, India\\
$^{2}$  Indian Institute of Science Education and Research, Pune, Maharashtra - 411008, India \\
$^{3}$ Indian Institute of Technology Guwahati, Guwahati - 781039, India\\
$^{4}$ National Institute of Technology, Rourkela - 769008, India}
\def\corrAuthor{Yogesh C. Joshi}
\def\corrEmail{yogesh@aries.res.in}
\usepackage{booktabs}

\begin{document}
\onecolumn
\firstpage{1}

\title[Nature of Mira variable IRAS 01257+6257]{Unveiling the nature of the Mira variable IRAS 01257+6257 in the field of open cluster NGC\,559}

\author[\firstAuthorLast ]{\Authors} 
\address{} 
\correspondance{} 

\extraAuth{}

\maketitle
\begin{abstract}
     We present a multi-epoch, multi-band study of the Mira variable IRAS 01257+6257, identified in the field of the open cluster NGC\,559 during our long-term photometric survey. Combining our observations with archival data provides a baseline of more than 15 years and shows significant optical variability. The star exhibits pulsation periods ranging from 479 to 503 days across different photometric bands. The observed period is consistent with the fundamental mode predicted by linear stability analysis, yielding a model-dependent estimate of the stellar mass of $1.57\pm0.05~M_{\odot}$. We also find a possible indication of a secondary modulation with a mean period of about 3082 days, corresponding to $P_{\rm mod}/P_{\rm pul}\sim6.3$. The wavelength-dependent shift of the phase of maximum light, together with a distinct hump on the rising branch in several bands, indicates substantial changes in atmospheric opacity over the pulsation cycle. We model the spectral energy distribution from 0.47 to 22 $\mu$m with the GRAMS grid of carbon-star models and obtain an effective temperature of $3000^{+160}_{-240}$ K, a luminosity of log L/L$_\odot$ = $3.94^{+0.11}_{-0.06}$ and a stellar radius of $344^{+115}_{-56}\,R_\odot$. The circumstellar shell is optically thin, $\tau_{11.3} = 0.02$, and reprocesses about 10\% of the stellar luminosity, giving a mass-loss rate of order 2.5 $\times$ 10$^{-8}$ M$_\odot$ yr$^{-1}$. The Gaia–2MASS Wesenheit index, $\Delta W_{\rm G2M} = 1.14$, together with the extremely red colours and the infrared excess, indicates a carbon-rich atmosphere. Our results characterise IRAS 01257+6257 as a probable carbon-rich Mira in an early stage of its dust-driven mass loss, offering a useful probe of pulsation and mass loss in evolved AGB stars.
\section{}
\tiny
 \keyFont{\section{Keywords:} Open cluster – Mira variable stars – Late Stellar Evolution – Photometric method}
\end{abstract}
\section*{Introduction}\label{sec-intro}
 Mira variables are a class of late-type long-period variables (LPVs) that fall into the most luminous phase of the Asymptotic Giant Branch (AGB), which is the final stellar evolutionary stage of low- to intermediate-mass (1-8 M$_\odot$) stars before the envelope ejection phase. These are pulsating stars that display large periodic variations in the optical and near-infrared (NIR) bands, and show a large-amplitude variation ($\Delta V$ varies from 2.5 up to 8-9 mag and $\Delta I$ from 0.8 up to 4-5 mag) with pulsation periods ranging from $\sim$ 100 to $\sim$ 1500 days \citep{1997JAVSO..25...57M, 2026ARA&A..64..103S}. Their pulsation periods are stable except for a few intriguing cases \citep{2005AJ....130..776T} where their light curves showed widely varying amplitudes from cycle to cycle. The period of a Mira variable is a good indicator of its age and/or initial mass \citep{2016MNRAS.455.2216C}. In addition to their long periods, Miras also have high observed amplitudes, particularly in the optical band. They have effective temperatures of approximately 3000 K and radii of several hundred solar radii and are believed to be in the late stages of the AGB phase. During the thermally pulsing AGB phase, Mira variables produce dust grains efficiently, have high mass-loss rates ($\dot{M} \sim 10^{-8} - 10^{-4} ~ M_\odot ~yr^{-1}$), and enrich the interstellar medium with dust \citep{2018A&ARv..26....1H,2025A&A...700A.187U}. In fact, the mass-losing winds from AGB stars are believed to be one of the major sources of dust in the Milky Way. Miras can be broadly classified as carbon-rich (C-rich; $C/O > 1$) or oxygen-rich (O-rich; $C/O < 1$), based on the relative surface abundances of carbon and oxygen. While the photometric light curves of O-rich Miras are generally stable over time, C-rich Miras often display slow, irregular variations in their mean brightness, which are commonly attributed to variable obscuration by circumstellar dust shells around the central star \citep{2026ARA&A..64..103S}.
 
At Aryabhatta Research Institute of Observational Sciences (acronym: ARIES), Nainital, (long=$79^{0}27^{'}$ E, lat= $29^{0}22^{'}$ N; Alt = 1950 m), we have been carrying out a long-term photometric survey of variable stars in some unstudied or poorly studied young and intermediate-age open clusters using various 1-m to 2-m class telescopes in India \citep{2012MNRAS.419.2379J, 2020MNRAS.499..618J, 2020MNRAS.492.3602J, 2022JAI....1140004J, 2023AJ....165...90M}. As part of the survey, we monitored an open cluster NGC\,559 \citep{2014MNRAS.437..804J, 2020MNRAS.499..618J} and found an unusual variability in the target field which was identified as a Mira variable in the Northern Sky Variability Survey Red Variables catalogue provided by \citet{2004AJ....128.2965W} and classified as IRAS 01257+6257 (RA = 01:29:11.52, DEC = +63:12:51.55; $l = 127^\circ.170, b = +0^\circ.654$) in the SIMBAD\footnote{https://simbad.u-strasbg.fr/simbad/}. Although IRAS 01257+6257 was found during our photometric monitoring of NGC\,559, it is not a physical member of the cluster and is merely located within its field of view. Its Gaia DR3 parallax is 0.108 $\pm$ 0.043 mas and the photogeometric distance is 6.025$^{+0.267}_{-0.232}$ kpc \citep{Bailer-Jones_2021_gaia_dist}, whereas recent Gaia based studies put NGC\,559 at 2.8$-$3.1 kpc. Its proper motion, ($\mu_{\alpha*}$, $\mu_{\delta}$) = ($-$1.478 $\pm$ 0.036, $+$0.298 $\pm$ 0.041) mas yr$^{-1}$, also differs from the cluster mean proper motion ($-$4.276 $\pm$ 0.077, $+$0.191 $\pm$ 0.088) mas yr$^{-1}$ reported by \citet{Hunt_2023A&A...673A.114H}.

The primary objective of this study is to analyze time-resolved photometric observations and investigate the characteristics of the Mira variable IRAS 01257+6257, identified in the field of the open cluster NGC\,559. The paper is organized as follows. Section~\ref{data} describes the observational data used in the present analysis. The photometric analysis is presented in Section~\ref{phot}, followed by the linear stability analysis in Section~\ref{lsa}. Section~\ref{spa} presents the spectroscopic analysis of the star. The results are discussed in Section~\ref{discuss}, and the main findings are summarized in Section~\ref{summary}.
\section{The Data}\label{data}
\subsection{Nainital Photometric Survey Data}\label{phot}
The multi-band photometric observations were obtained from three observing facilities in India, which include the 1-m Sampurnanand Telescope (ST) at Nainital, the 2-m Himalayan Chandra Telescope (HCT) at Hanle, and the 2-m Indian Girawali Observatory (IGO) near Pune.  Observations of NGC\,559 were conducted over a period of three years, with a detailed observing log and description of the observations presented by \citet{2020MNRAS.499..618J}. The data were reduced using standard IRAF routines, and stellar photometry was performed using the {\tt DAOPHOT II} point-spread-function (PSF) fitting package. We obtained photometric measurements of IRAS 01257+6257 spanning approximately 31 and 21 nights in the $V$ and $I$ bands, respectively, over the three-year observing period. These observations yielded a total of 1314 $V$-band frames and 155 $I$-band frames. The seeing during the observations typically ranged from 1.1 to 3.7 arcsec. Despite the extended temporal baseline of our observations, the phase coverage of the source lacks completeness owing to the sparse sampling of the survey. We therefore supplemented our observations with the archival photometric observations of IRAS 01257+6257 in several passbands from different sources.
\subsection{Archival Photometric Data}\label{archive}
\subsubsection{ASAS-SN survey}
We have extracted photometric data for the Mira variable star from the All Sky Automated Survey for SuperNovae (ASAS-SN)\footnote{https://asas-sn.osu.edu}, which is basically an automated survey program to search for new supernovae and other astronomical transients \citep{2017PASP..129j4502K}. $V$ and $g$-band time-series photometric data were compiled from the survey data. The observations affected by atmospheric turbulence were filtered out by excluding all data points where the Full Width at Half Maximum, $ FWHM > 2.5$ pixels. Because only a negligible number of data points exhibited this issue, the threshold successfully eliminated outliers without much impact on analysis. Additionally, observations with missing error values were removed from the final dataset.
\subsubsection{Gaia survey}
Gaia has been surveying the entire sky down to a magnitude of about $G$=21 mag and has reported photometric and astrometric data points for about 2 billion stars \citep{2023A&A...674A...1G}. We retrieved $BP$, $RP$, and $G$ band time-series data from the Gaia Data Release 3 database\footnote{https://gea.esac.esa.int/archive/}. To ensure that the data points are reliable, we excluded epoch photometry marked with a $True$ in the reject flag across all three Gaia bands, which left us with 62 data points in each filter, with a total time duration of about 1000 days.
\subsubsection{ZTF survey}
The Zwicky Transient Facility (ZTF)\footnote{https://www.ztf.caltech.edu/} is a wide-field time-domain astronomical survey using a 47-square-degree camera on the 48-inch Samuel Oschin Telescope at Palomar Observatory in California. The $zg$ and $zr$ time-series data were obtained from the ZTF DR24 archive \citep{2019PASP..131a8003M}. Following the ZTF release notes, observations flagged by the photometric quality flag ($catflags$) as being affected by clouds or moonlight were considered unreliable and duly removed. In addition, measurements fainter than the catalog limiting magnitude were excluded from the analysis. The ZTF $zi$-band dataset contained only 31 data points, resulting in a poorly constrained and highly uncertain variability analysis with substantial scatter. Therefore, the $zi$-band data were not included in our analysis.
\subsubsection{NeoWISE survey}
The \textit{Wide-field Infrared Survey Explorer} (WISE; \citet{2010AJ....140.1868W}) is a 40-cm space telescope in low-Earth orbit that surveyed the entire sky in 2010 in four infrared bands centered at 3.4, 4.6, 12, and 22~$\mu$m \citep{2010AJ....140.1868W}. The survey continued as NEOWISE\footnote{https://neowise.ipac.caltech.edu/} for an additional 10.6 years using the two shortest wavelength detectors \citep{2014ApJ...792...30M}. Mid-infrared time-series photometry in the $W1$ and $W2$ bands was retrieved for this star from the NASA/IPAC Infrared Science Archive (IRSA). These data provide a nearly continuous mid-infrared light curve spanning about 10 years, enabling the long-term variability study of the target star.
\subsubsection{ATLAS survey}
ATLAS (Asteroid Terrestrial-impact Last Alert System)\footnote{https://atlas.fallingstar.com/} is an asteroid-impact early-warning system developed by the University of Hawaii. It comprises four 50-cm telescopes that conduct wide-field observations in the Cyan ($c$) and Orange ($o$) filters \citep{2018PASP..130f4505T}. We retrieved the $c$- and $o$-band time-series photometric data from the ATLAS archive. The combined observations in these two filters span more than 3000 days, providing a long temporal baseline for studying the variability of the source.

We also retrieved time-series data from TESS\footnote{https://tess.mit.edu/} observations through the Mikulski Archive for Space Telescopes (MAST\footnote{https://archive.stsci.edu/}) covering Sectors 18, 24, 25, 58, 78, and 85. Because each individual TESS sector monitors only for approximately 27 days, the light curves showed only localized increasing or decreasing trends. Since Miras are long-period variables with a period of a few hundred days, further analysis could not be performed on a single-sector basis. Hence, we have not used TESS data in our analysis. Table~\ref{tab:observation} summarizes the observational details and photometric data included in the present study. This includes survey names, observed filters, observing duration, temporal span, and number of accumulated data points from each survey. In total, we found a temporal baseline of more than 15 years for the present study. For the spectral energy distribution analyses of this source, we also used single-epoch measurements from IRAS \citep{1988iras....1.....B}, 2MASS \citep{2006AJ....131.1163S}, AKARI/IRC \citep{2010A&A...514A...1I}, and AllWISE \citep{2010AJ....140.1868W, AllWISE_Explanatory_Supplement_2013} surveys.
\begin{table}
\centering
\caption{Log of multi-epoch, multi-band observations of IRAS 01257+6257 obtained from various photometric surveys.}
\vspace{2mm}
\label{tab:observation}
\begin{tabular}{lcccc}
\toprule
\textbf{Source} & \textbf{Band} & \textbf{Start Date -- End Date} & \textbf{Observation Span (days)} & \textbf{Total Data Points} \\
\midrule
\addlinespace
\textbf{NTL}     & V & 12-10-2010 -- 13-11-2013 & 1128 & 1314 \\
                 & I & 11-11-2010 -- 24-10-2013 & 1078 & 155 \\
\addlinespace              
\textbf{ASAS-SN} & V & 01-02-2012 -- 27-11-2018 & 2491 & 425 \\
                 & g & 23-06-2018 -- 13-01-2024 & 2030 & 691 \\
\addlinespace
\textbf{Gaia}    & BP & 03-10-2014 -- 14-05-2017 & ~~954 & ~~62 \\
                 & RP & 03-10-2014 -- 14-05-2017 & ~~954 & ~~62 \\
                 & G  & 28-08-2014 -- 14-05-2017 & ~~990 & ~~62 \\
\addlinespace
\textbf{ZTF}     & zg & 20-05-2018 -- 21-10-2025 & 2711 & 625 \\
                 & zr & 18-05-2018 -- 21-10-2025 & 2713 & 1541 \\
\addlinespace
\textbf{NeoWISE} & W1 & 05-02-2014 -- 21-01-2024 & 3637 & 443 \\
                 & W2 & 05-02-2014 -- 21-01-2024 & 3637 & 443 \\
\addlinespace
\textbf{ATLAS}   & o & 09-08-2017 -- 05-03-2026 & 3130 & 2707 \\
                 & c & 23-08-2017 -- 20-02-2026 & 3103 & 728 \\
\bottomrule
\end{tabular}
\end{table}

\subsection{Archival Spectroscopic Data}\label{spec}
Low-resolution spectra of IRAS\,01257+6257 were obtained from the Gaia Data Release~3 (DR3)\footnote{https://www.cosmos.esa.int/web/gaia/dr3} Blue Photometer (BP) and Red Photometer (RP) slitless prism spectrographs \citep{2023A&A...674A...1G}. The spectrum has resolving power of $R\sim30$--100 across the BP range and $R\sim70$--100 across RP \citep{2023A&A...674A...2D}. We retrieved the externally calibrated sampled mean spectrum \citep{2023A&A...674A...3M} through the Gaia archive DataLink service using the \texttt{GaiaXPy} toolkit. This spectrum provides the absolute flux distribution on a uniform 2\,nm grid for 343 samples spanning 336--1020\,nm, and supplies the continuous flux distribution required to identify the molecular absorption features.
\section{Photometric Analysis}\label{phot}
\subsection{Photometric light curves and period investigation}\label{sec:light_curve}
To determine the pulsation period from our unevenly and sparsely sampled photometric data, we employed the Lomb--Scargle periodogram \citep{Lomb_1976, Scargle_1982}, 
which is well suited for identifying periodic signals in irregularly sampled time-series data. The photometric analysis was done independently on each photometric band of the survey data. The statistical significance of the detected peaks in each band was assessed using the False Alarm Probability (FAP), which provides an estimate of the likelihood that a given periodogram peak arises from random fluctuations. We used the FAP as an initial criterion for assessing the significance of the detected variability. The dominant variability period may not always appear as the strongest peak in the Lomb-Scargle periodogram (LSP), but can also be the second or a subsequent period \citep{2024A&A...682A..88P}. We therefore extracted the four strongest Lomb–Scargle periodogram peaks across all bands. In certain bands, the secondary period aligns with harmonics at \(P/2\) and \(P/3\), showing a very low false alarm probability. These spurious or misleading peaks in Lomb--Scargle periodograms can arise from the temporal sampling or cadence of a survey. This effect is particularly apparent in NEOWISE data, which has an observing cadence of approximately six months, in contrast to much denser sampling provided by the other surveys used in this study. The sparse temporal sampling of NEOWISE can introduce sampling-related features into the power spectrum, potentially producing misleading peaks such as the primary peak at 58.20 days. The phase-folded light curves also reveal harmonic features in several data sets. The long-term light curves of ASAS-SN and ZTF filters display a secondary harmonic, manifested as a broad hump adjacent to the primary maximum. The phase-folded light curves in the ASAS-SN $g$-band and the ZTF $zg$-band show asymmetric or broadened features. A $P$/2 harmonic is evident in the ASAS-SN $g$-band, ZTF $zg$-band, and NTL $I$-band data. In contrast, the ASAS-SN $V$-band data manifest a $P$/3 harmonic. These harmonic features are likely associated with the non-sinusoidal morphology of the Mira light curve.
%
\begin{figure}
        \centering
    \includegraphics[width=0.98\linewidth]{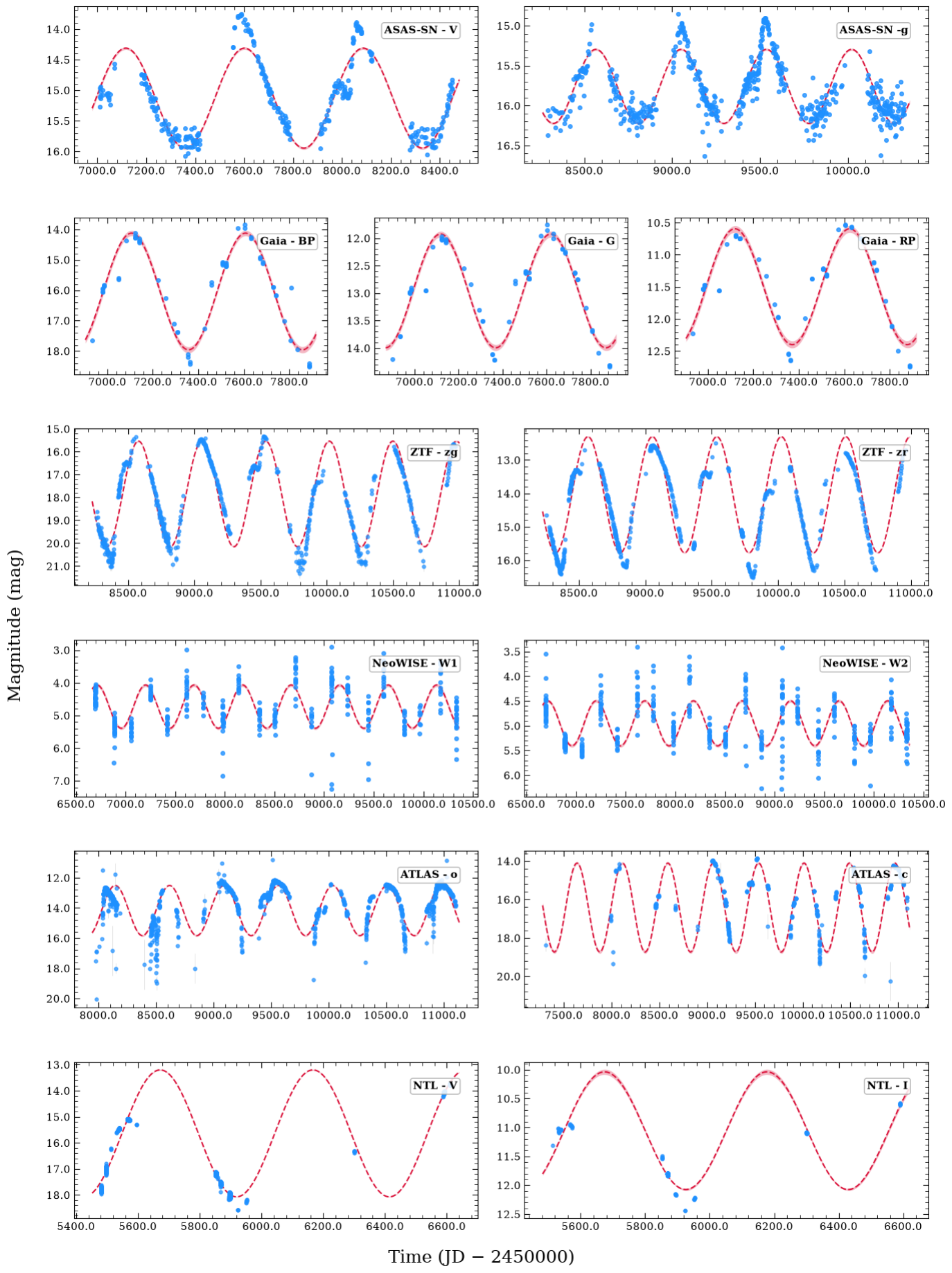}
    \caption{Multi-band light curves of IRAS 01257+6257 from various photometric surveys with dashed red curves representing the sinusoidal fit with their respective periods}.
    \label{fig:lc}
\end{figure}
%
\begin{table}
\centering
\caption{Photometric parameters derived across multiple surveys. Filter name, peak wavelength, period, mean magnitude, and amplitude of variation are given in various columns.}
\vspace{2mm}
\label{tab:param}
\begin{tabular}{cccccc}
\toprule
\textbf{Source} &  \textbf{Band}  & \textbf{$\lambda_0$}  & \textbf{Period}  & \textbf{Mean Magnitude} & \textbf{Amplitude}  \\ 
                &                &  \textbf{(nm)}  & \textbf{(day)}  & \textbf{(mag)} & \textbf{(mag)}  \\ 
\midrule
ASAS-SN & g  & 475.0  & $484.53 \pm 4.14$ & $15.76 \pm 0.01$ & $0.46 \pm 0.01$  \\
ASAS-SN & V  & 546.8  & $484.97 \pm 6.29$ & $15.13 \pm 0.01$ & $0.82 \pm 0.02$  \\
ATLAS   & c  & 533.0  & $484.08 \pm 4.81$ & $16.42 \pm 0.04$ & $2.31 \pm 0.07$  \\
ATLAS   & o  & 678.5  & $478.77 \pm 4.25$ & $14.17 \pm 0.03$ & $1.66 \pm 0.04$  \\
Gaia    & BP & 511.0  & $499.12 \pm 3.12$ & $16.04 \pm 0.06$ & $1.92 \pm 0.08$  \\
Gaia    & G  & 622.0  & $495.70 \pm 4.41$ & $12.96 \pm 0.03$ & $1.04 \pm 0.04$  \\
Gaia    & RP & 777.0  & $500.70 \pm 3.16$ & $11.50 \pm 0.03$ & $0.90 \pm 0.04$  \\
ZTF     & zg & 480.3  & $479.08 \pm 1.60$ & $17.84 \pm 0.02$ & $2.31 \pm 0.03$  \\
ZTF     & zr & 643.4  & $485.62 \pm 4.90$ & $14.04 \pm 0.01$ & $1.74 \pm 0.02$  \\
NTL     & V  & 546.8  & $503.44 \pm 4.50$ & $15.64 \pm 0.01$ & $2.44 \pm 0.02$  \\
NTL     & I  & 806.0  & $494.41 \pm 5.19$ & $11.06 \pm 0.02$ & $1.02 \pm 0.03$  \\
NeoWISE & W1 & 3400.0 & $493.67 \pm 2.43$ & ~~$4.73 \pm 0.03$  & $0.66 \pm 0.04$  \\
NeoWISE & W2 & 4600.0 & $490.02 \pm 1.44$ & ~~$4.95 \pm 0.02$  & $0.46 \pm 0.02$  \\
\bottomrule
\end{tabular}
\end{table}


The photometric light curves of IRAS 01257+6257 and the corresponding cyclic variation for the estimated period across six different surveys are illustrated in Figure~\ref{fig:lc}. The pulsation periods derived from the different photometric bands, along with the mean magnitude and amplitude of variability for each light curve, are listed in the last three columns of Table~\ref{tab:param}. We observed different mean magnitudes and amplitudes of the variability. The pulsation periods of the star range from 479 to 503 days across different photometric bands, with a mean period of 491 days. Our photometric light curves in both the $V$ and $I$ bands do not adequately sample the maxima. However, using our model-derived period, we estimate a V-band amplitude of 2.44$\pm$0.02 mag and an I-band amplitude of 1.02$\pm$0.03 mag. Because of the incomplete phase coverage at maximum light in Nainital data, we consider these values as approximate estimations. Furthermore, the $I$-band data show significant deviations, primarily arising from sparse and relatively limited data sampling and incomplete phase coverage, we excluded this band from further detailed analysis. Our multi-band multi-epoch analysis showed a non-monotonic relationship between wavelength and amplitude.
\subsection{Phase Lag}
To analyze the wavelength-dependent phase differences in the photometric light curves of IRAS 01257+6257, we calculated the peak phase ($\phi_{\rm max}$), the relative phase shift ($\Delta\phi$), and the time lag for each photometric band with respect to the Gaia $RP$ band as the reference filter. Here, $\phi_{\rm max}$ is the phase at which the Mira variable reaches maximum light, derived from sinusoidal fitting of each phase-folded light curve. The relative phase lag ($\Delta\phi$) is defined as the difference between the peak phase of a given band and that of the reference filter, formulated as $\Delta\phi = \phi_{\rm max} - \phi_{\rm max, Gaia(RP)}$. We adopt the Gaia \(RP\) band as the reference filter because it provides a clear distinction between the \(\phi_{\rm max}\) values of the optical and mid-infrared bands in the present data. A negative value indicates that the phase in that filter leads the reference band, while a positive value represents a lag. The time lag is calculated by multiplying the relative phase shift to the mean pulsation period ($P$), such that $\text{Time Lag} = \Delta\phi \times P$. In Table~\ref{tab:lag}, we provide the parameters obtained in our phase lag analysis, which include the phase of maximum flux, the phase offset relative to the Gaia $RP$-band, and the corresponding time lag. The bands whose central wavelength is less than Gaia $RP$ lead, whereas those with wavelengths greater than Gaia $RP$ lag. \citet{2021ApJS..257...23I} also observed that the maxima of optical light curves occur before those of the infrared. \citet{Smith_2006} attributed the observed lag to differences in opacity in the stellar atmosphere rather than geometrical effects. 
\begin{table}[t]
\centering
\caption{Phase comparison and phase lags relative to the Gaia $RP$-band. The columns list the filter, central wavelength, phase of maximum flux, phase offset relative to the $RP$-band, and the corresponding time lag. Here, $T_0$ is taken as $JD=2458000$ for all the bands. Uncertainties on $\Delta\phi$ include the $RP$-band uncertainty added in quadrature, and time-lag uncertainties are $P\,\sigma_{\Delta\phi}$.}
\vspace{2mm}
\label{tab:lag}
\begin{tabular}{ccrrr}
\toprule
\textbf{Band} & \textbf{$\lambda_0$ (nm)} & \textbf{$\phi_{max}$} & \textbf{$\Delta \phi$} & \textbf{Time Lag (d)} \\
\midrule
ASAS-SN g  & 475.0  & $0.11 \pm 0.01$ & $-0.20 \pm 0.01$ &  $-96.91 \pm 4.92$   \\
ZTF zg     & 480.3  & $0.23 \pm 0.02$ & $-0.08 \pm 0.02$ &  $-38.33 \pm 9.58$   \\
Gaia BP    & 511.0  & $0.28 \pm 0.01$ & $-0.03 \pm 0.01$ &  $-14.97 \pm 4.99$   \\
ATLAS c    & 533.0  & $0.30 \pm 0.01$ & $-0.01 \pm 0.01$ &  $ -4.84 \pm 4.84$   \\
ASAS-SN V  & 546.8  & $0.19 \pm 0.01$ & $-0.12 \pm 0.01$ &  $-58.20 \pm 4.91$   \\
NTL V      & 546.8  & $0.30 \pm 0.01$ & $-0.01 \pm 0.01$ &  $ -5.03 \pm 5.03$   \\
Gaia G     & 622.0  & $0.30 \pm 0.01$ & $-0.01 \pm 0.01$ &  $ -4.96 \pm 4.96$   \\
ZTF zr     & 643.4  & $0.19 \pm 0.02$ & $-0.12 \pm 0.02$ &  $-58.27 \pm 9.73$   \\
ATLAS o    & 678.5  & $0.30 \pm 0.02$ & $-0.01 \pm 0.02$ &  $ -4.79 \pm 9.58$   \\
Gaia RP    & 777.0  & $0.31 \pm 0.01$ & $ 0.00 \pm 0.01$ &  $  0.00 \pm 5.00$   \\
NeoWISE W1 & 3400.0 & $0.46 \pm 0.02$ & $ 0.15 \pm 0.02$ &  $ 74.05 \pm 9.88$   \\
NeoWISE W2 & 4600.0 & $0.46 \pm 0.02$ & $ 0.15 \pm 0.02$ &  $ 73.50 \pm 9.80$   \\
\bottomrule
\end{tabular}
\end{table}
Furthermore, the optical maximum is governed by the strengths of molecular absorption bands in the cool upper atmospheric layers. The optical spectra of carbon stars are predominantly characterized by absorption features of C$_2$ and CN, whereas the near-infrared spectra exhibit features of C$_2$H$_2$, HCN, C$_3$, and CO. Since CN and C$_2$ form deeper in the stellar atmosphere than C$_2$H$_2$, C$_3$, and HCN, these molecules are affected at different times by the propagation of shock waves through the atmosphere.

Phase lag is also believed to be associated with the absorption features and molecular band strengths of TiO and VO \citep{1998A&A...330.1109A}. Since dust impact in C-rich Miras is more prominent than in O-rich Miras, phase lags are more noticeable in C-rich Miras due to their thick atmospheres containing HCN, CH$_4$, CO, and C$_2$H$_2$ molecules. The phase lag may also results from the propagation of perturbations through the extended atmosphere where different carbon molecules are present at different depths. This results in shocks generated in the interior boundary and propagating forward in shock fronts in the stellar atmosphere, imparting a change in temperature, density, and velocity \citep{1998A&A...330.1109A}. 
\begin{table}
\centering
\caption{The parameters obtained in the periodic variation of the photometric colors across different surveys.}
\vspace{2mm}
\label{Tab:col}
\begin{tabular}{rcccc}
\toprule
\textbf{Color} & \textbf{Mean color difference} &\textbf{Period}&\textbf{Amplitude} \\ 
               & \textbf{(mag)} &\textbf{(day)}&\textbf{(mag)} \\ 
               \midrule
Gaia (BP-G)     &  3.08 $\pm$ 0.04 & 496.1 $\pm$ 7.0 & 0.91 $\pm$ 0.10 \\
Gaia (G-RP)     &  1.46 $\pm$ 0.01 & 480.0 $\pm$ 6.4 & 0.12 $\pm$ 0.01 \\
Gaia (BP-RP)    &  4.54 $\pm$ 0.04 & 493.9 $\pm$ 6.3 & 1.04 $\pm$ 0.10 \\ 
ASAS-SN (g-V)   &  0.62 $\pm$ 0.01 & 485.5 $\pm$ 0.1 & 0.36 $\pm$ 0.01 \\ 
ZTF (zg-zr)     &  3.76 $\pm$ 0.02 & 490.9 $\pm$ 0.7 & 1.01 $\pm$ 0.02 \\
NEOWISE (W2-W1) &  0.26 $\pm$ 0.03 & 484.9 $\pm$ 6.8 & 0.20 $\pm$ 0.03 \\
ATLAS (c-o)     &  2.19 $\pm$ 0.04 & 475.1 $\pm$ 0.1 & 2.18 $\pm$ 0.05 \\
\bottomrule
\end{tabular}
\end{table}

\subsection{Color variation}
\begin{figure}
        \centering
        \includegraphics[width=\linewidth]{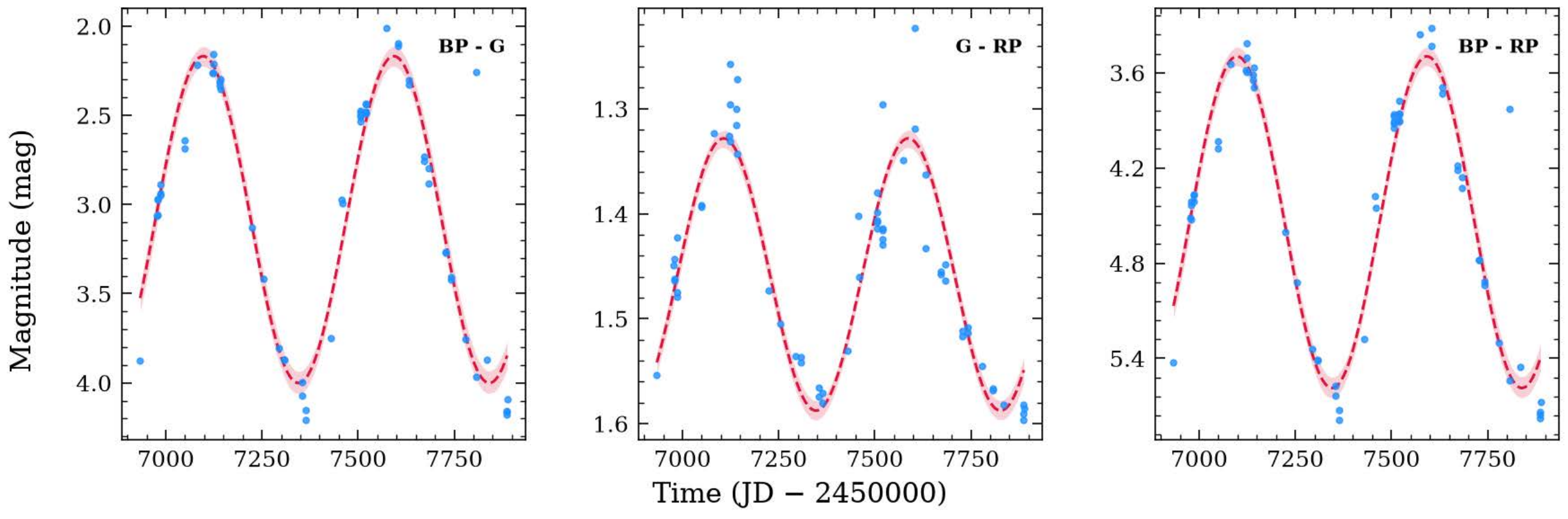}
    \caption{Temporal variations in the Gaia photometric colour indices $(BP-G)$, $(G-RP)$, and $(BP-RP)$ of IRAS 01257+6257. The best-fit sinusoidal variations are shown as red dashed lines. The thickness in each red curve represents the uncertainty in the sinusoidal fit.}
    \label{Fig:col}
\end{figure}

We derived various color indices for IRAS 01257+6257 based on the available data. In Table~\ref{Tab:col}, we give photometric color indices for seven different survey bands. While simultaneous multi-band data were available in Gaia over a long period, it was not the case for other surveys. For them, we determined colour indices based on mean magnitudes in individual bands. For Gaia photometric bands, we have drawn the time evolution of the color index in Figure~\ref{Fig:col}, which displays a sinusoidal variation over time. It shows an exceptionally high color variation of 3.5 to 6 mag in $(BP-RP)$ color, with a mean color index of 4.54$\pm$0.04 mag. \citet{1998A&A...330.1109A} suggested that the color index may be significantly affected by shocks which are created through the pulsation. Table~\ref{Tab:col} presents the parameters derived from periodic variations in photometric colors in different surveys.
\subsection{Long-Term periodicity}
\begin{figure}
        \centering       
    \includegraphics[width=0.98\linewidth]{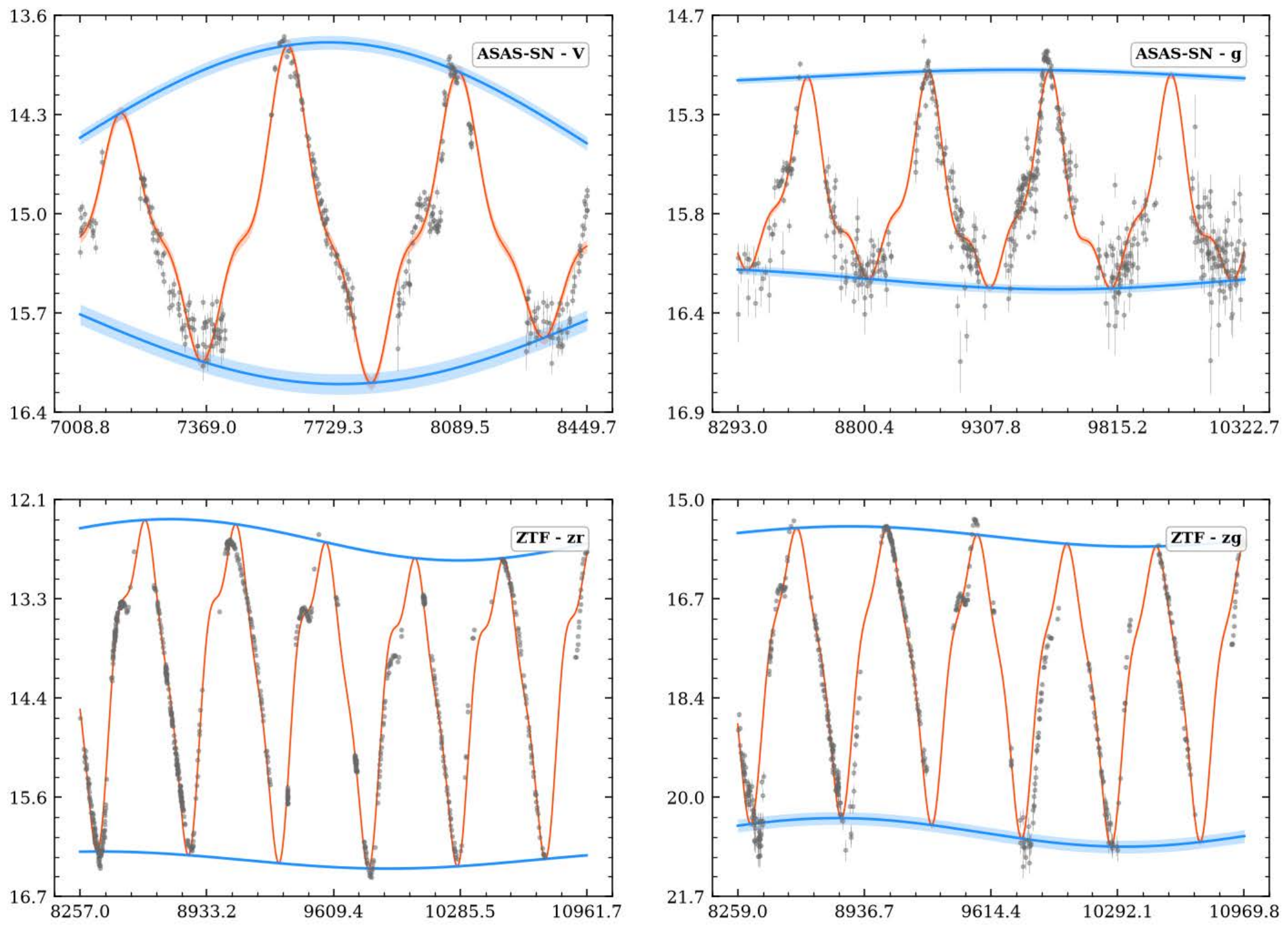}
    \caption {Long-term photometric evolution of IRAS 01257+6257 across ZTF-$zg$ and ZTF-$zr$ bands in lower panels and ASAS-SN-$V$ and $g$ bands in upper panels. The red curves trace the Mira pulsations over time, while the blue curves represent the best-fit polynomials, suggesting approximate long-term periodicities of 3077, 3086, 3083, and 3083 days in ZTF-$zg$, ZTF-$zr$, ASAS-SN-$V$, and ASAS-SN-$g$ bands, respectively. The thickness in the blue curve represents the uncertainty in the polynomial fit. The hump in the rising branch of the light curves is noticeable in all the bands.} 
    \label{fig:ltp}
\end{figure}

Many studies have shown that most carbon-rich Mira variables display long-term modulations of their parameters, particularly pulsation periods \citep[e.g.,][]{1999PASP..111...94P, 1999PASP..111...98P, 2000A&AS..145..283K, 2012JAVSO..40..516W}. In Figure~\ref{fig:ltp}, we show the long-term evolution of IRAS 01257+6257 in ZTF-$zg$ and ZTF-$zr$ bands, along with ASAS-SN - $V$ and $g$ bands. While the NEOWISE, ATLAS, and NTL data were not drawn because of their poor phase coverage and clustering of observations around specific epochs, the Gaia data span a relatively short time baseline. We fit each light curve with a multi-harmonic sinusoidal model. For finding the envelope, the mean brightness and the pulsation amplitude both are made to vary over time. The model parameters are found by minimising chi square, with the initial parameters from Lomb–Scargle estimates. While the ZTF-$zg$ and $zr$ bands data cover more than five cycles, allowing us to determine the secondary period reliably in both bands, the ASAS-SN - $V$ and $g$ bands data cover relatively fewer cycles. Therefore, for the latter two bands, we initially restricted the period search to within 500 days of the estimated period and subsequently determined the secondary periods by minimizing the residuals. The curves shown in Figure~\ref{fig:ltp} show an outer envelope variation with periods of \(P_{zg} = 3077.3 \pm 40.2\text{ days}\), \(P_{zr} = 3086.5 \pm 26.3\text{ days}\), \(P_{V} = 3083.6 \pm 54.6\text{ days}\), and \(P_{g} = 3080.0 \pm 58.3\text{ days}\), respectively. This gives a mean period of $\approx$ $3081.6 \pm 23.3$ days for the modulation period resulting in a period ratio of \(P_{\text{mod}}/P_{\text{pul}} \approx 6.3\). \citet{2022arXiv220909144P} noted that one-third to one-half of the red giants investigated in their study showed a long secondary period and a pulsating period in a ratio of 5 to 10, consistent with the ratio found in the case of IRAS 01257+6257.
%
%

Long-term period evolution is a well-established phenomenon in Mira variables, particularly with carbon-rich spectra \citep{1990ASPC...11..446P}, although it has been reported in relatively few cases, largely because robustly measuring such changes requires sufficiently long and well-sampled datasets. In carbon-rich Mira variables, this long-term period evolution may be associated with circumstellar obscuration caused by carbon dust grains. \citet{1996A&A...307..481B} suggest that the local gravity away from the core is too small to fight against the massive outward velocities of the pulsation. Because of this, expanding gas particles do not have sufficient time to fall back to their starting positions within a single period. When radiation pressure is not strong, this delay forces the upper atmosphere into a non-sinusoidal behavior. \citet{2000A&AS..145..283K} found such long-term periodicity in many Miras, including RY UMa and RS Aur, specifically, RY UMa shows a large period ratio of 16 between the modulated and pulsating cycles and is reported to be due to rotational-pulsation effects. 

 Furthermore, we detected a hump on the ascending branch of the pulsation cycle of IRAS~01257+6257, shortly before the star reaches maximum light. The hump is clearly pronounced in the ASAS-SN $V$ and $g$ bands and in the ZTF $zr$ and $zg$ bands as seen in Figure~\ref{fig:ltp}. Similar features have been reported in Mira variables during high-amplitude pulsation phases \citep[see, e.g.,][]{2004AAS...205.5407T}. More recently, \citet{2026arXiv260602229G} reported a similar feature in the long-period Mira variable T Cephei. These humps are thought to arise from changes in the molecular opacity of the stellar atmosphere, particularly that dominated by TiO. During the pulsation cycle, the expansion and heating of the red-giant atmosphere modify the molecular layers, where molecules such as TiO and VO can strongly absorb the emergent radiation \citep{2026arXiv260602229G}, thereby producing a temporary reduction in the observed flux followed by a secondary maximum in the light curve.
\subsection{Infrared properties of the Mira variable}\label{ir}
 We investigate the infrared properties of the Mira variable IRAS 01257+6257 using photometric data from the HST Guide Star catalogue \citep{2008AJ....136..735L}, Gaia \citep{2023A&A...674A...1G}, and NEOWISE surveys \citep{2014ApJ...792...30M}. The \href{http://vizier.nao.ac.jp/viz-bin/VizieR}{Guide Star} data were taken from its source catalog, and the Gaia and NEOWISE data were taken from their archival databases. We computed synthetic JWST/NIRCam magnitudes ($F070W = 13.14$\,mag, $F090W = 10.34$\,mag) from the Gaia DR3 BP/RP spectrophotometry using the \texttt{GaiaXPy} synthetic photometry module \citep{2023A&A...674A...3M}. The $F070W$ bandpass (605--793\,nm) lies entirely within the 336--1020\,nm range covered by the Gaia XP spectra, while, the $F090W$ bandpass (788--1024\,nm) extends marginally beyond the red limit of the XP range. The integration of the NIRCam transmission profile of $F090W$ bandpass shows that only 0.06\% of the photon-weighted filter response lies at $\lambda > 1020$\,nm, where the transmission has fallen to below 3\% of its peak value. Weighting by the observed spectral shape of IRAS\,01257+6257, which is still rising at the red limit, this corresponds to $\sim 0.1$\% of the in-band flux, or $\sim 0.001$\,mag. The synthetic $F090W$ magnitude is therefore almost unaffected. The synthetic infrared photometry reveals a prominent near-infrared excess, quantified by the magnitude difference between Gaia DR3 $BP$ band and JWST/NIRCam $F090W$ band, which is $\sim6$ mag. This large colour difference highlights the extreme redness of the source and is consistent with strong suppression of short-wavelength emission by its carbon-rich atmosphere.

The infrared photometry further demonstrates a substantial infrared excess in IRAS 01257+6257. At the far-red optical to near-infrared boundary ($\sim700$--$900$ nm), the Gaia $RP$, USNO-B1.0 catalog\footnote{https://irsa.ipac.caltech.edu/data/USNO/USNO\_B1/usnob1\_description.html}, and JWST/NIRCam $F090W$ magnitudes range from $\sim10.34$ to $11.68$ mag, whereas the source becomes considerably brighter at longer wavelengths, reaching to $\sim4.73$ and $4.95$ mag in the NEOWISE W1 and W2 bands (see, Table\ref{tab:param}). The infrared excess increases monotonically with pulsation period, and with a pulsation period of $\sim491$ days, and IRAS 01257+6257 lies towards the long-period, high-infrared-excess end of this relation. The pronounced increase in flux from the optical to the mid-infrared is consistent with the established correlation between pulsation period and infrared excess in long-period variables \citep{1981ApJ...245L..75D}. The large infrared excess is also consistent with the presence of circumstellar dust. As discussed by \citet{1990AJ.....99.1173L}, circumstellar dust shells around late-type stars are expected to form during the AGB phase, when thermal instabilities in the helium-burning shell are accompanied by enhanced pulsation and mass loss. The resulting circumstellar dust shells can produce substantial infrared emission and characteristic dust-grain features, providing a natural explanation for the strong infrared excess as observed in IRAS 01257+6257.
\subsection{Spectral Energy Distribution}\label{sec:sed}
We constructed the spectral energy distribution of IRAS 01257+6257 from 21 photometric measurements spanning 0.47--22.2 $\mu$m. For the eleven optical bands and the two NEOWISE bands ($W1$, $W2$), we used the mean magnitudes derived from the light-curve analysis of \autoref{sec:light_curve} and listed in \autoref{tab:param}, rather than single-epoch catalogue values. As we see in \autoref{tab:param}, the semi-amplitudes reach as high as 2.44 mag in $V$, so an SED assembled from measurements taken at uncorrelated phases is not a meaningful representation of the mean energy distribution of the star. Because flux is logarithmic in magnitude, the time-averaged flux exceeds the flux at the mean magnitude. For a sinusoidal variation of semi-amplitude ($a$), the two flux values differ by $\langle F\rangle / F(\langle m\rangle) = I_0(0.4\ln 10\,a)$, where $I_0$ is the modified Bessel function of the first kind. We applied this correction to each phase-averaged band. The additional near- and mid-infrared points are single-epoch measurements from 2MASS \citep{2006AJ....131.1163S}, AKARI/IRC \citep{2010A&A...514A...1I}, IRAS \citep{IRAS_1984, 1988iras....1.....B} and AllWISE $W3$, $W4$ \citep{2010AJ....140.1868W, AllWISE_Explanatory_Supplement_2013}. For these observations, we added a representative pulsation amplitude in quadrature to the catalogue uncertainty. All passband identifications, pivot wavelengths and zero points were taken from the SVO Filter Profile Service\footnote{https://svo2.cab.inta-csic.es/theory/fps/}. The full data set is given in \autoref{tab:sed_photometry}.

\begin{table*}[t]
\caption{Photometry used for the spectral energy distribution of
IRAS\,01257+6257. Pivot wavelengths and zero points are from the SVO Filter
Profile Service. Column 6 gives the pulsation spread adopted as the
uncertainty, in parentheses where it is a representative value
\citep{2006MNRAS.369..751W} rather than a measured semi-amplitude.}
\label{tab:sed_photometry}
\centering
\small
\setlength{\tabcolsep}{2.5pt}
\begin{tabular}{llccl cc l c}
\hline\hline
Survey & Band & $\lambda_{\rm piv}$ & System & Magnitude / Flux &
$a$ & $A_\lambda$ & $F_\lambda^{0}$ & Epoch \\
 & & ($\mu$m) & & & (mag) & (mag) &
(erg\,s$^{-1}$\,cm$^{-2}$\,\AA$^{-1}$) & \\
\hline
ASAS-SN & $g$ & 0.470 & AB & 15.76 $\pm$ 0.01 & 0.46 & 2.87 & $3.59\times10^{-14}$ & 2018-06--2024-01 \\
ZTF & $z_g$ & 0.478 & AB & 17.84 $\pm$ 0.02 & 2.31 & 2.81 & $1.15\times10^{-14}$ & 2018-05--2025-10 \\
Gaia & $G_{\rm BP}$ & 0.511 & Vega & 16.04 $\pm$ 0.06 & 1.92 & 2.56 & $3.23\times10^{-14}$ & 2014-10--2017-05 \\
ATLAS & $c$ & 0.529 & AB & 16.42 $\pm$ 0.04 & 2.31 & 2.44 & $2.48\times10^{-14}$ & 2017-08--2026-02 \\
ASAS-SN & $V$ & 0.550 & Vega & 15.13 $\pm$ 0.01 & 0.82 & 2.30 & $3.04\times10^{-14}$ & 2012-02--2018-11 \\
NTL & $V$ & 0.550 & Vega & 15.64 $\pm$ 0.01 & 2.44 & 2.30 & $4.51\times10^{-14}$ & 2010-10--2013-11 \\
Gaia & $G$ & 0.622 & Vega & 12.96 $\pm$ 0.03 & 1.04 & 1.94 & $1.22\times10^{-13}$ & 2014-08--2017-05 \\
ZTF & $z_r$ & 0.642 & AB & 14.04 $\pm$ 0.01 & 1.74 & 1.85 & $6.18\times10^{-14}$ & 2018-05--2025-10 \\
ATLAS & $o$ & 0.675 & AB & 14.17 $\pm$ 0.03 & 1.66 & 1.72 & $4.18\times10^{-14}$ & 2017-08--2026-03 \\
Gaia & $G_{\rm RP}$ & 0.777 & Vega & 11.50 $\pm$ 0.03 & 0.90 & 1.37 & $1.33\times10^{-13}$ & 2014-10--2017-05 \\
NTL & $I$ & 0.786 & Vega & 11.06 $\pm$ 0.02 & 1.02 & 1.34 & $1.90\times10^{-13}$ & 2010-11--2013-10 \\
2MASS & $J$ & 1.239 & Vega & 7.70 $\pm$ 0.02 & (0.90) & 0.61 & $4.57\times10^{-13}$ & 1998-10-07 \\
2MASS & $H$ & 1.649 & Vega & 6.34 $\pm$ 0.02 & (0.75) & 0.39 & $4.69\times10^{-13}$ & 1998-10-07 \\
2MASS & $K_s$ & 2.164 & Vega & 5.76 $\pm$ 0.02 & (0.60) & 0.26 & $2.70\times10^{-13}$ & 1998-10-07 \\
NEOWISE & $W1$ & 3.368 & Vega & 4.73 $\pm$ 0.03 & 0.66 & 0.15 & $1.32\times10^{-13}$ & 2014-02--2024-01 \\
NEOWISE & $W2$ & 4.618 & Vega & 4.95 $\pm$ 0.02 & 0.46 & 0.09 & $2.87\times10^{-14}$ & 2014-02--2024-01 \\
AKARI & $S9W$ & 8.851 & Jy & 0.55 $\pm$ 0.01\,Jy & (0.40) & 0.03 & $2.17\times10^{-15}$ & 2006-05--2007-08 \\
IRAS & 12\,$\mu$m & 11.036 & Jy & 0.38 $\pm$ 0.06\,Jy & (0.40) & 0.02 & $9.55\times10^{-16}$ & 1983-02--1983-11 \\
AllWISE & $W3$ & 12.072 & Vega & 4.38 $\pm$ 0.01 & (0.40) & 0.02 & $1.17\times10^{-15}$ & 2010-01--2010-11 \\
AKARI & $L18W$ & 18.922 & Jy & 0.23 $\pm$ 0.03\,Jy & (0.35) & 0.01 & $1.96\times10^{-16}$ & 2006-05--2007-08 \\
AllWISE & $W4$ & 22.194 & Vega & 4.13 $\pm$ 0.02 & (0.35) & 0.01 & $1.14\times10^{-16}$ & 2010-01--2010-11 \\
\hline
\end{tabular}
\end{table*}

%
\begin{figure}
    \centering
    \includegraphics[width=0.7\textwidth, height=0.75\textwidth]{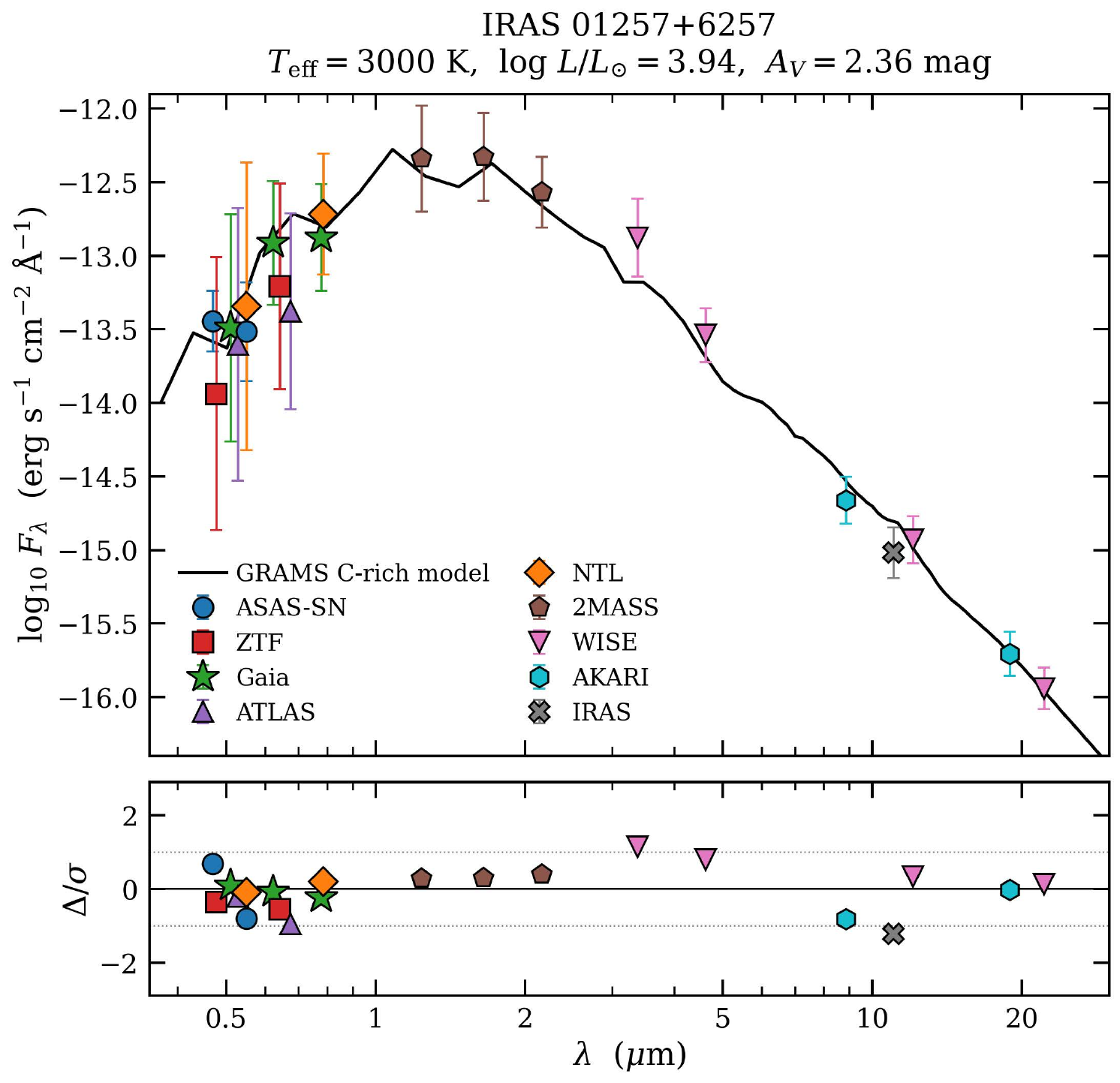}
    \caption{
    Spectral energy distribution of IRAS 01257+6257. Symbols show the 21 dereddened photometric points, one symbol and colour per survey, the error bars include the pulsation semi-amplitude and the uncertainty in the reddening. The solid curve is the best-fitting model of the GRAMS C-rich grid ($T_{\rm eff} = 3000^{+160}_{-240}$ K, $\log L/L_\odot = 3.94^{+0.11}_{-0.06}$, $\tau_{11.3} = 0.02$) at $d = 6.025^{+0.267}_{-0.232}$ kpc. The lower panel shows the residuals in units of the adopted uncertainty, with $\pm 1\sigma$ marked; $\chi^2/{\rm dof} = 0.38$. All photometry is listed in \autoref{tab:sed_photometry}.
    } 
    \label{fig:sed_carbon_star}
\end{figure}
%
The interstellar extinction is the largest source of uncertainty in the fit, and this is a difficult sightline on which to measure it. The star lies almost in the Galactic plane, at $b \simeq +0.7^{\circ}$, where the dust column rises steeply with distance and is patchy on scales of a few arcminutes. Three-dimensional maps built on Gaia parallaxes and photometry lose their depth resolution long before 6 kpc and saturate at a column well below the two-dimensional total of \citet{Schlafly_2011}. We therefore tie the extinction instead to the open cluster NGC\,559, which lies in the same direction. The studies of NGC\,559 place its reddening at $E(B-V) = 0.76 \pm 0.06$ mag \citep{2014MNRAS.437..804J, Hunt_2023A&A...673A.114H}, and we adopt this value for IRAS\,01257+6257 in this study. Because IRAS\,01257+6257 lies well beyond the cluster along the same sightline, this is a firm lower limit to its reddening, and the parameters derived below are correspondingly lower limits. Fluxes were dereddened with the \citet{Fitzpatrick1999} law for $R_V = 3.1$, giving $A_V = 2.36$ mag, and converted to absolute units using the distance $d = 6.025^{+0.267}_{-0.232}$ kpc from the photogeometric catalogue of \citet{Bailer-Jones_2021_gaia_dist}. Longward of 3.33 $\mu$m, where the \citet{Fitzpatrick1999} parametrisation ends, we joined a $\lambda^{-1.61}$ power law that reproduces the mid-infrared slope \citep{Indebetouw2005}.

We fitted the dereddened photometry with the GRAMS grid of carbon-star models \citep{Srinivasan2011}, in which COMARCS hydrostatic carbon-rich model atmospheres \citep{Aringer2009} are processed through the 2DUST radiative-transfer code \citep{2DUST_Ueta_Meixner_2003}. The grid samples $T_{\rm eff}$ from 2600 to 4000 K in steps of 100 K, carbon-to-oxygen ratios C/O $= 1.4$, 2 and 5, ten surface gravities from $\log g = -1.0$ to $-0.2$ in steps of 0.1 dex and one at $0.0$, twelve optical depths $\tau_{11.3}$ from 0.001 to 4 spaced by 0.2 to 0.6 dex, and inner shell radii $R_{\rm in} = 1.5$, 3, 4.5, 7 and $12\,R_\star$, with amorphous carbon and SiC grains and the gas-to-dust ratio $\Psi = 200$ \citep{Jura1986}. It is populated at a single stellar mass, $2\,M_\odot$, at every temperature except 2600 K, where it adds $1\,M_\odot$, and 3000 K, where it adds 1, 3 and $5\,M_\odot$. We used the $2\,M_\odot$ subset of 5455 models. The grid suits the present object because a carbon-rich Mira falls within it across all parameters, and our solution lies in its interior in $T_{\rm eff}$, $\tau_{11.3}$ and $R_{\rm in}$ rather than at an edge. It does sit at the highest of the three carbon-to-oxygen ratios, but C/O is unconstrained by the fit, so that edge carries no weight. This analysis is subject to two important limitations. The atmospheres are hydrostatic and cannot reproduce the shock-driven structure of a large-amplitude Mira, so the temperature we quote is that of the equivalent hydrostatic photosphere of a phase-averaged energy distribution, and the dust shell is spherically symmetric and of a single composition. Since the quoted uncertainties are expressed as amplitudes in magnitudes, they are symmetric in logarithmic flux but translate into strongly asymmetric uncertainties in linear flux, as illustrated in \autoref{fig:sed_carbon_star}. We therefore formed the residuals in magnitudes and minimised $\chi^2 = \sum_i [2.5\log_{10}(F_i^{\rm obs}/F_i^{\rm mod})/\sigma_i]^2$. The uncertainty of each band adds three contributions in quadrature, $\sigma_i^2 = \sigma_{{\rm cat},i}^2 + a_i^2 + (\delta A_{\lambda,i})^2$: the catalogue error, the pulsation spread $a_i$ of that band listed in \autoref{tab:sed_photometry}, and the uncertainty of the extinction at that wavelength, $\delta A_\lambda = R_V \times \sigma_{E(B-V)} \times (A_\lambda/A_V) $, which is 0.19 mag at $V$ and falls with $A_\lambda$ towards the infrared. For the thirteen phase-averaged bands the pulsation spread is the semi-amplitude of the sinusoidal fit itself; for the eight single-epoch measurements we adopted a representative semi-amplitude, from 0.90 mag in $J$ to 0.35 mag at 22 $\mu$m, interpolated between the semi-amplitudes of \autoref{tab:param} and the near-infrared amplitudes of Galactic carbon Miras measured by \citet{2006MNRAS.369..751W}. These are generous, and $\chi^2$ per degree of freedom falls below unity as a result, so the uncertainties we derive below are conservative in the same measure. For each model, we solved analytically for the single multiplicative factor that scales it to the data, so the luminosity varies continuously and does not depend on the grid nodes. We then evaluated all 5455 models rather than running a minimizer, so the solution we quote is the global minimum of the grid rather than a local one.


\begin{table}[t]
\caption{Parameters of the GRAMS fit to IRAS\,01257+6257 and their
uncertainties. The formal term is the full extent of the region in which the $\chi^2$, profiled over every other grid parameter, stays within $\Delta\chi^2 = 1$ of the minimum; for the luminosity the analytic error of the scale factor, $0.054$ dex, is added to it in quadrature. The grid term is half of the grid step. The error due to distance term follows from $d = 6025^{+267}_{-232}$ pc and affects only the luminosity. The last column adds the three in quadrature.}
\label{tab:sed_params}
\centering
\vspace{2mm}
\begin{tabular}{lccccl}
\hline\hline
\vspace{1mm}
Parameter & Value & Formal & Grid & Distance & Adopted \\
\hline
$T_{\rm eff}$ (K)        & $3000$  & $-231/+149$    & $\pm 50$   &      & $3000^{+160}_{-240}$ \\
$\log L/L_\odot$         & $3.94$  & $-0.05/+0.10$  &    & $\pm 0.04$   & $3.94^{+0.11}_{-0.06}$ \\
$R_\star$ ($R_\odot$)    & $344$   & \multicolumn{3}{c}{propagated from the two above} & $344^{+115}_{-56}$ \\
$M_{\rm bol}$ (mag)      & $-5.10$ & \multicolumn{3}{c}{from $\log L/L_\odot$}         & $-5.10 \pm 0.27$ \\
$\tau_{11.3}$            & $0.02$  & $0.008-0.02$   &    &      & $0.02$ ($0.008-0.02$) \\
$R_{\rm in}$ ($R_\star$) & $3$     & $1.5-7$        &    &      & $3$ ($1.5-7$) \\
C/O                      & $5$     & \multicolumn{3}{c}{unconstrained ($2$ and $5$ within $\Delta\chi^2 < 1$)} &  \\
$\log g$                 & $-0.4$  & \multicolumn{3}{c}{unconstrained ($-0.6$ to $0.0$ within $\Delta\chi^2 < 1$)} &  \\
\hline
\end{tabular}
\end{table}

The best-fitting model has $T_{\rm eff} = 3000$ K and $\log L/L_\odot = 3.94$, with $\chi^2 = 7.2$ for 19 degrees of freedom, or $\chi^2/{\rm dof} = 0.38$. If we count all six fitted quantities as free, rather than $T_{\rm eff}$ and the scale factor alone, it gives 0.48 and changes nothing that follows. Eighteen models lie within $\Delta\chi^2 < 1$ of the minimum, nine of them at 3000 K, seven at 2800 K and two at 3100 K. The $\chi^2$ profiled over every other grid parameter crosses $\Delta\chi^2 = 1$ at 2769, 2834, 2928 and 3149 K, so the region within $1\sigma$ is not a single interval: a shallow rise at 2900 K, where the preferred inner radius changes from 3 to $1.5\,R_\star$, separates it into two. We take the full extent of that region, 2769 to 3149 K, as the formal interval, which is the conservative reading and the one consistent with quoting the luminosity from the whole $\Delta\chi^2 < 1$ set. Beyond this region, the surface rises steeply towards higher temperatures, passing $\Delta\chi^2 = 4$ by 3300 K and $\Delta\chi^2 = 10$ by 3700 K, and more gently towards lower ones, reaching only $\Delta\chi^2 = 2.0$ at 2600 K, the cool edge of the grid. The temperature is therefore bounded more firmly from above than from below.

We separate three contributions to the uncertainties and list them in \autoref{tab:sed_params}. The formal error is the full extent of the $\Delta\chi^2 = 1$ region of the profiled $\chi^2$, which runs from 2769 to 3149 K in $T_{\rm eff}$ and from 3.93 to 4.02 in $\log L$, or $-231/+149$ K in $T_{\rm eff}$ and $-0.01/+0.09$ dex in $\log L$ about the best fit; to this the scale factor adds its own analytic error of 0.054 dex. The grid contributes half of a grid step, 50 K in $T_{\rm eff}$, and nothing in $\log L$, which is continuous. The unconstrained distance contributes an additional uncertainty of approximately $0.04$ dex. Adding these in quadrature, we obtain $T_{\rm eff} = 3000^{+160}_{-240}$ K and $\log L/L_\odot = 3.94^{+0.11}_{-0.06}$, equivalent to $M_{\rm bol} = -5.10 \pm 0.27$, and the Stefan--Boltzmann radius implied by them is $R_\star = 344^{+115}_{-56}\,R_\odot = 1.60$ au. We did not interpolate within the grid, because the minimum is wider than the grid spacing in every parameter the data constrain: the $\Delta\chi^2 = 1$ region spans 381 K in $T_{\rm eff}$, or 3.8 grid steps, six steps in $\log g$, and three grid values in $\tau_{11.3}$. Interpolation would therefore shift the minimum by much less than its own uncertainty, and it would require interpolating radiative-transfer output that varies non-linearly with $\tau_{11.3}$ and $R_{\rm in}$. We left the carbon-to-oxygen ratio and the surface gravity free, and neither is constrained. The best fit at C/O $= 2$ lies within $\Delta\chi^2 < 1$ of the one at C/O $= 5$ and that at C/O $= 1.4$ within $\Delta\chi^2 = 1.3$, as does every surface gravity in the range $-0.6 \le \log g \le 0.0$, and the luminosity changes by only 0.08 dex across them. Stellar mass cannot be fitted, because the grid carries a single mass at almost every temperature, but the best fit falls at 3000 K, one of the two temperatures that it samples in mass as well. Models that differ only in mass give $\Delta\chi^2 \le 0.3$ there and luminosities that agree to 0.01 dex over $1-5\,M_\odot$, so the mass we assume does not affect the result.

The radiative-transfer fit requires a modest amount of circumstellar dust, but the shell is optically thin, and what the SED constrains is its optical depth rather than a dust temperature. We obtain $\tau_{11.3} = 0.02$ ($0.008 - 0.02$ at $1\sigma$, the interval being one-sided because the best fit lies at its upper end), equivalent to $\tau_{1\,\mu{\rm m}} = 0.21$ ($0.09 - 0.21$) for the amorphous-carbon opacity of the grid ($\kappa \propto \lambda^{-1}$). Integrating the attenuation over the model photosphere, the shell absorbs and re-emits between 5 and 13\% of the stellar luminosity, with $L_{\rm dust}/L_\star = 0.125$ at the best fit. The corresponding dust mass-loss rate is $\dot{M}_{\rm dust} \simeq 1.3 \times 10^{-10}\,M_\odot\,{\rm yr}^{-1}$, and for the gas-to-dust ratio $\Psi = 200$ adopted in the grid \citep{Jura1986} the total mass-loss rate is $\dot{M} \simeq 2.5 \times 10^{-8}\,M_\odot\,{\rm yr}^{-1}$. Since this scales with the expansion velocity assumed in the models, it should be taken as an order-of-magnitude value. It is modest for a Mira of this period, and places IRAS\,01257+6257 among the less obscured carbon Miras rather than among the dust-enshrouded, extreme objects.

Because the shell is optically thin, its inner radius is only weakly constrained. The best fit has $R_{\rm in} = 3\,R_\star$, and everything from $1.5$ to $7\,R_\star$ lies within $1\sigma$ of it (equivalently $5.2 \times 10^{2}$ to $2.4 \times 10^{3}\,R_\odot$ for $R_\star = 344\,R_\odot$). This range overlaps the inner radii of $2-20\,R_\star$ found for Mira variables by \citet{1998MNRAS.293...18G}. However, the agreement should not be read as a confirmation. An optically thin shell carries almost no information about where its inner edge lies, so the comparison is a consistency check rather than a measurement. The grain temperature at the inner edge, $T_{\rm in}$, is correspondingly confined only to $994-1774$ K. We stress that $T_{\rm in}$ is not an independent parameter of the fit. In the GRAMS models, it follows from $T_{\rm eff}$ and $R_{\rm in}$ by radiative equilibrium, so this range is a restatement of the range in $R_{\rm in}$ rather than a measurement of a dust temperature. It is nevertheless of interest that the best fit itself, $R_{\rm in} = 3\,R_\star$, gives $T_{\rm in} = 1411$ K, close to the condensation temperature of amorphous carbon, so that the data are consistent with dust forming at the condensation radius as expected for a carbon Mira.

Taken together, these parameters suggest that the star is a carbon-rich Mira in a relatively early phase of dust-driven mass loss. The envelope is optically thin at all wavelengths covered by our photometry, it intercepts about a tenth of the stellar radiation, and the implied mass-loss rate of order $10^{-8}\,M_\odot\,{\rm yr}^{-1}$ is one to two orders of magnitude below the rates of the extreme, infrared-selected carbon stars whose photospheres are no longer visible at optical wavelengths. A single dust temperature is therefore not a well-defined quantity for this star. The grain temperature falls from $\sim 1400$ K at the condensation radius to a few hundred kelvin in the outer envelope, and because the emission is optically thin, the mid-infrared flux measures the dust column rather than the temperature at any particular radius. We therefore characterize the envelope by its optical depth, the fraction of the stellar luminosity it reprocesses, and the mass-loss rate, which are the quantities our photometry constrains, and we do not assign it a temperature or a characteristic emitting radius. The luminosity we obtain, $\log L/L_\odot = 3.94$, sits $0.14$ dex above the value of $3.80$ that the period--luminosity relation of \citet{feast_2006} for the carbon-rich Miras gives at $P = 491$ d, within the scatter of that relation.
\section{Linear stability analysis}\label{lsa}
To understand the origin of the variability, we constructed models of IRAS 01257+6257 in the mass range 1 to 2.5 M$_{\odot}$ using the effective temperature of 3000 K determined in this study and solar chemical composition ($X$ = 0.70, $Y$ = 0.28 and $Z$ = 0.02, where $X$, $Y$ and $Z$ represent hydrogen, helium and heavier elements mass fractions, respectively). We have used the estimated value of luminosity log L/L$_{\odot}$ $\approx$  3.94 from the present study.  For model construction, we have integrated the stellar structure equations from the photosphere up to a sufficiently deep interior (having a temperature of 10$^7$ K). Stefan-Boltzmann’s law and photospheric pressure are used as initial boundary conditions, while rotation and magnetic fields are disregarded. For the onset of convection, Schwarzschild's criterion is used. Convection is treated using the standard mixing length theory \citep{bohm_1958} with the value of 1.5 for the pressure scale height ($\alpha_{MLT}$ = 1.5), and OPAL tables \citep{rogersiglesias1992,iglesias1996} are used for the opacity.
%
\begin{figure}
    \centering
   \includegraphics[scale=0.9]{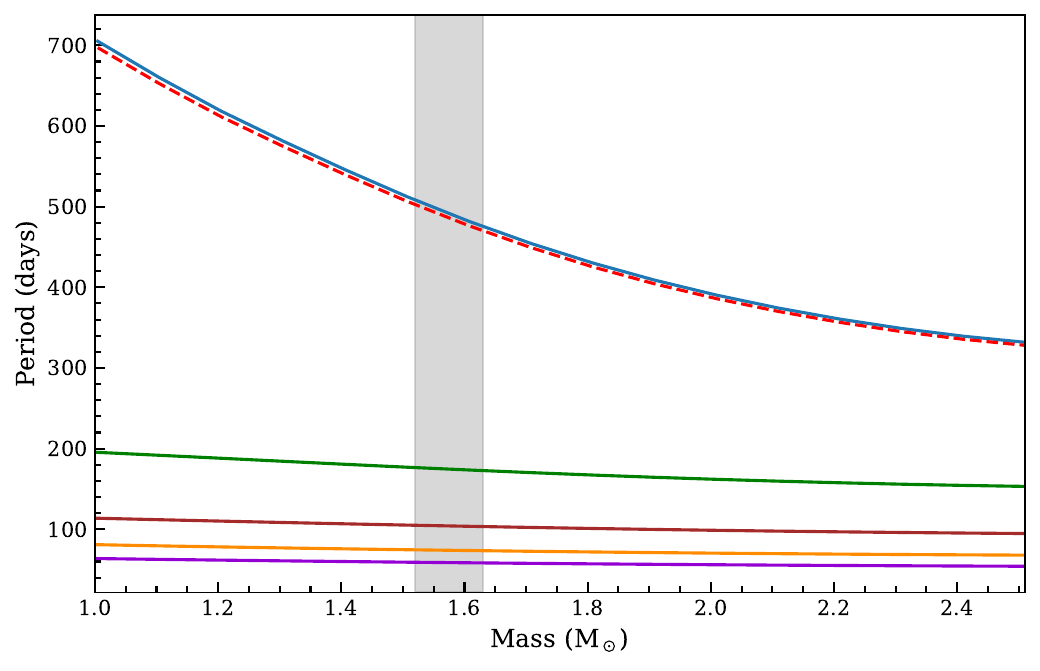}
    \caption{Outcomes of the linear stability analysis for models of IRAS 01257+6257. The periods of five pulsation modes are shown as a function of stellar mass. The uppermost curve corresponds to the fundamental mode, while the lower curves represent higher-order modes. The shaded region represents the estimated mass with the uncertainty in mass estimates.}
    \label{modal} 
\end{figure}

 Linearized pulsation equations described by \citet{gg1990b} are used to perform linear stability analysis. For the treatment of convection, the frozen-in approximation as mentioned by \citet{baker_1965} has been used. These linearized equations form an eigenvalue problem which is solved using the Riccati method as mentioned by \citet{gg1990a}. The obtained eigenfrequencies are generally normalized by the global free-fall timescale and plotted as a function of fundamental parameters such as mass or effective temperature of the models \citep[see e.g.,][]{yadav_2016, yadav_2021}. The outcomes of the linear stability analysis performed for the models of IRAS 01257+6257 are presented in Figure \ref{modal} where periods of the five low-order modes are plotted as a function of stellar mass. The fundamental mode has periods ranging from approximately 330 to 700 days, while the higher overtones show substantially shorter periods and a smaller range, as expected. The obtained fundamental periods for the considered models is broadly consistent with the earlier theoretical work \citep[see e.g.,][]{ostlie_1986}. As the classical large-amplitude Mira variables are generally considered to be fundamental-mode pulsators \citep{wood_1996, willson_2012, trabucchi_2021}, a comparison between the observational period and theoretically obtained fundamental-mode pulsation period can enable us to constrain mass of the Mira variables. The observationally found period between 479 and 503 days in different bands for IRAS 01257+6257 thus corresponds to the interpolated model mass of 1.52 to 1.63 M$_{\odot}$, with a mean mass of $1.57 \pm0.05$ M$_{\odot}$. We emphasize that this mass range depends on fundamental parameters such as the effective temperature and luminosity adopted for the star's models.

 Fundamental mode sensitivity to different stellar parameters has been discussed by \citet{trabucchi_2019}. For a given mass, radius, helium abundances and metallicity, the isolated C/O correction can be described as $\frac{P_{\rm C/O}}{P_{\rm ref}} = \left[\frac{(\mathrm{C/O})}{(\mathrm{C/O})_{\rm ref}}\right]^{-0.01455}$ where $P_{\rm C/O}$, $P_{\rm ref}$, $C/O$ and ${C/O}_{\rm ref}$ denote the fundamental mode pulsation period corresponding to the chosen C/O ratio, the fundamental mode pulsation period for the reference chemical composition, the carbon-to-oxygen abundance ratio of the model being considered and the reference solar carbon-to-oxygen ratio, respectively. Adopting ${C/O}_{\rm ref}=0.54954$ \citep[consistent with][]{trabucchi_2019}, we find that the fundamental-mode period decreases by approximately 0.87$\%$ and 1.13$\%$ for C/O ratios of 1.0 and 1.2, respectively. Accordingly, the fundamental period has also been estimated for a C/O ratio of 1.2 and presented in Fig. \ref{modal} using a dashed red line. This estimated fundamental period does not substantially differ from the fundamental period determined using the solar chemical composition.

\begin{figure}
    \centering
    \includegraphics[width=0.49\textwidth]{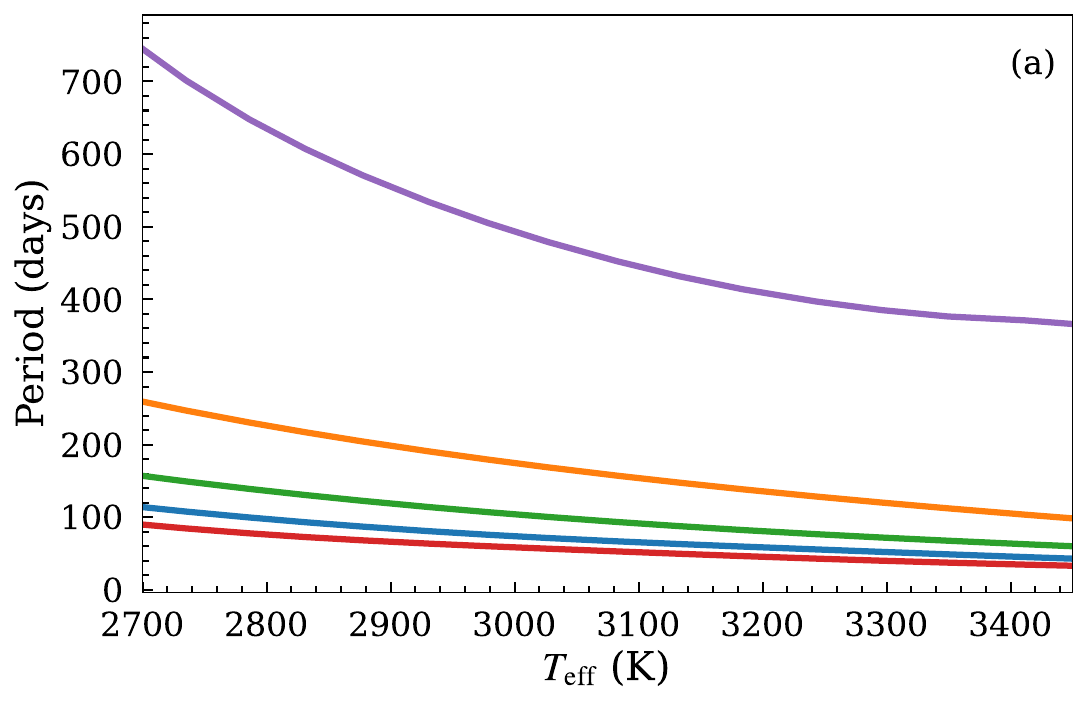}
    \hfill
    \includegraphics[width=0.49\textwidth]{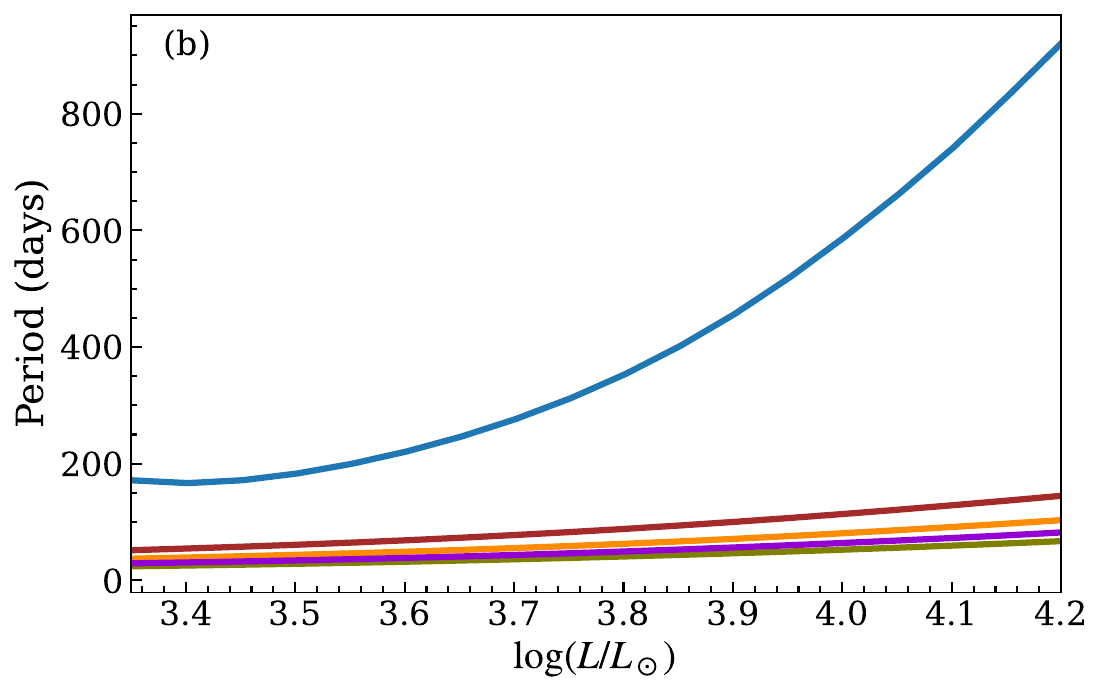}
    \caption{Periods of the fundamental mode and other overtones are given as a function of effective temperature (a) and luminosity (b) for the fixed-mass models of IRAS 01257+6257.}
    \label{modal2}
\end{figure}

To understand the effect of other fundamental parameters of the star on the pulsation periods, we have constructed two additional sequences of models having the same mass (1.57 M$_{\odot}$) but different effective temperature and luminosity. The adopted effective temperature and luminosity (log L/L$_{\odot}$) are in the range of 2700 K to 3500 K and 3.3 to 4.2, respectively. These model sequences have a similar chemical composition to that adopted in the previous sequence. The findings of the linear stability analysis for these two sequences are presented in Fig. \ref{modal2}. As expected, periods associated with different modes increase as effective temperature decreases, and conversely, more luminous models have larger periods. A similar pattern is also observed in more complex modal diagrams of B-type supergiants \citep[see e.g.,][]{dasgupta_2026}.
%
%
\section{Spectroscopic Analysis}\label{spa}
\begin{figure}
    \centering
    \includegraphics[width=0.7\textwidth]{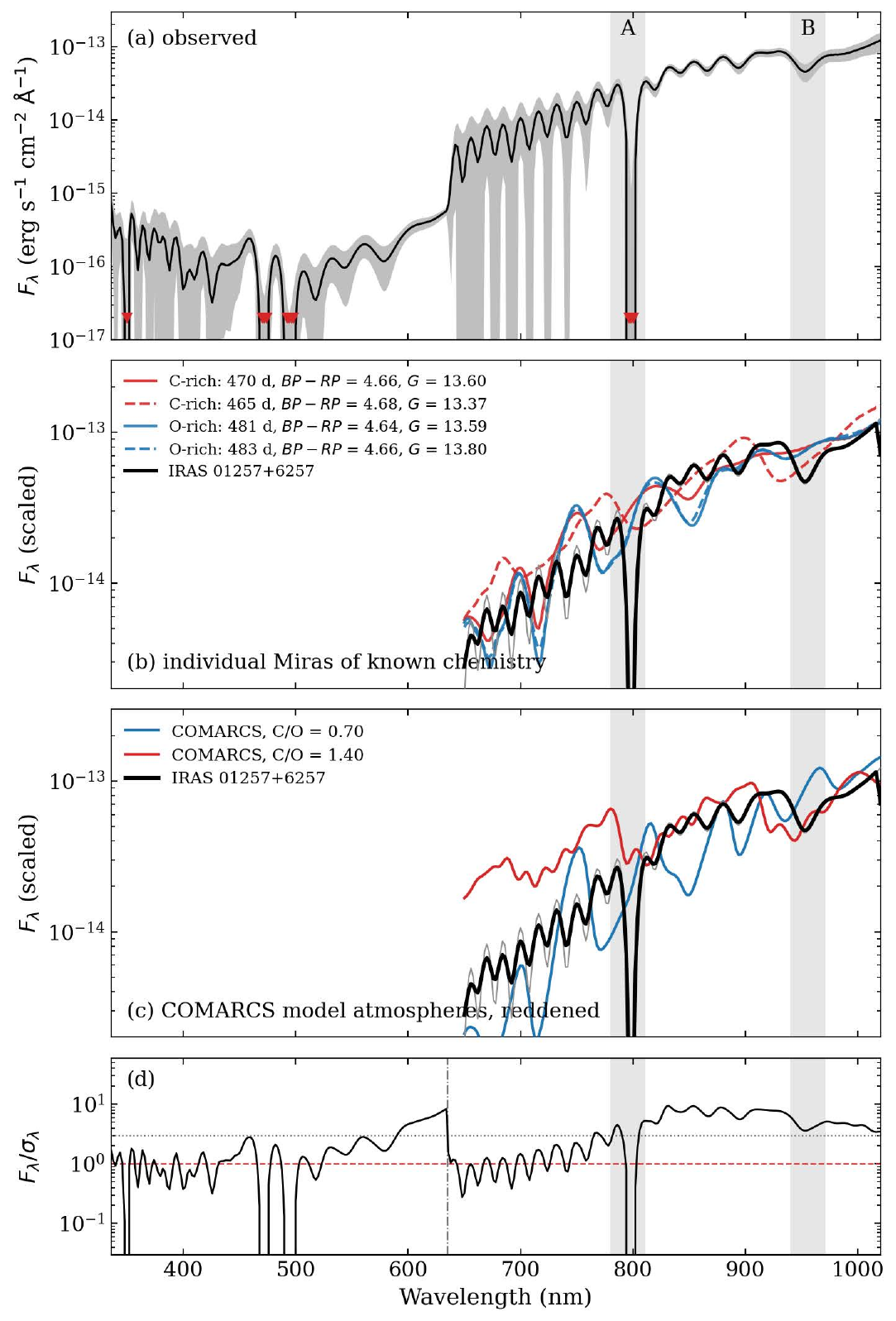}
    \caption{Gaia DR3 XP spectrum of IRAS\,01257+6257. Windows $A$ ($780-810$ nm) and $B$ ($940-970$ nm) are shaded in every panel. 
    (a) Sampled mean spectrum (black) with its $1\sigma$ uncertainty (grey); red triangles mark samples of negative flux, which cannot be drawn on a logarithmic axis. 
    (b) Comparison with the two carbon-rich (red) and two oxygen-rich (blue) Gaia Miras nearest the target in period, colour and $G$, each labelled with those quantities. The target is drawn twice: thin grey at the native $2$ nm sampling, bold black averaged over one $10$ nm resolution element. 
    (c) The same comparison with two COMARCS model atmospheres at $T_{\rm eff} = 3000$ K,  convolved to $R = 85$, and reddened by $E(B-V) = 0.76$. In (b) and (c) every spectrum carries a single multiplicative constant, set so that its median flux over $850-1020$ nm equals that of the target and no continuum fitting or rectification is applied. 
    (d) Signal-to-noise ratio per sample; the dashed and dotted lines mark $S/N = 1$ and $3$, the dot-dashed line the BP/RP changeover at $635$ nm.} 
    \label{fig:xp_spectrum}
\end{figure}

We retrieved the sampled mean BP/RP spectrum of IRAS\,01257+6257 ($R_\lambda \sim 50$, covering $336-1020$ nm) from the Gaia DR3 archive \citep{2023A&A...674A...3M} and it is shown in \autoref{fig:xp_spectrum}. The spectrum rises steeply from $\sim 630$ nm towards the red, as expected for a very cool, heavily reddened Mira, and the overall shape is consistent with the effective temperature of $3000$ K obtained from the SED in Sect.~\ref{sec:sed}.
%
%
Two broad dips, near $780-810$ nm (window $A$) and $940-970$ nm (window $B$), are present in the spectrum. We have examined whether either carries information on the chemistry of the atmosphere. We compared it with the two carbon-rich and the two oxygen-rich Gaia DR3 Miras lying closest to IRAS\,01257+6257 in period, colour and $G$ magnitude, with chemical types from the \texttt{is\_cstar} flag of the DR3 long-period-variable catalogue \citep{Lebzelter2023}. Their periods, $465-483$ day, lie close to the $491$ day of IRAS\,01257+6257 and their colours match it to within $0.06$ mag. We also compared it with COMARCS hydrostatic model atmospheres \citep{Aringer2016,Aringer2019} at $T_{\rm eff} = 3000$ K for $0.30 \le \mathrm{C/O} \le 2.00$, convolved down to $R = 85$ to match the Gaia XP resolution element, and reddened with the $E(B-V)$ of Sect.~\ref{sec:sed}, and two of them are plotted. Every spectrum carries a single multiplicative constant, fixed so that its median flux over $850-1020$ nm equals the target flux, so that shapes are compared at a common distance and luminosity without any rectification of the data.

We measured each window against a baseline drawn through $\log F_\lambda$ between the $25$ nm intervals on either side of it. The target has dips of $37$\% in window $A$ and $29$\% in window $B$. The four comparison stars have dips of $0-16$ and $0-10$\%, and the carbon-rich stars among them do not differ from the oxygen-rich ones. The larger sample behaves the same way, the depths we measure for $581$ carbon-rich and $581$ oxygen-rich Miras overlap almost completely in both windows. The models agree for window $A$, which they predict at $10-14$\% for every C/O ratio. They do predict window $B$ to be a carbon diagnostic, deeper by $13-19$\% when C/O $>$ 1 and in emission by $17$\% when C/O $<$ 1, but the real spectra of the two classes show no such difference. The target is deeper than every model in both windows. What does set the depth of both windows is the quality of the spectrum. We repeated the measurement on matched Miras whose own spectra are as faint as that of IRAS\,01257+6257 ($BP$ $S/N < 10$, against $5.3$ for the target), $99$ carbon-rich and $97$ oxygen-rich stars. The median depth of window $A$ rises from $0.5$ to $11.5$\% for the carbon stars and from $8.7$ to $31.8$\% for the oxygen-rich ones, and that of window $B$ from $1.4$ to $4.6$ and from $2.6$ to $11.4$\%. Nearly 30\% of the faint oxygen-rich stars show a window $A$ at least as deep as that of IRAS 01257+6257. Ordinary Miras of either chemistry therefore show both features once their spectra are as poorly measured as this one. The depth of these windows depends on how well the spectrum is measured and not on the star, so neither tells us anything about its chemistry. The spectrum provides further support for this interpretation. IRAS\,01257+6257 lies at $b = +0.65^\circ$ in a crowded, heavily reddened field, and over $650-800$ nm, where window $A$ falls, the median signal-to-noise ratio per $2$ nm sample is only $1.2$. At 798 nm, close to the centre of that window, $796-800$ nm, the flux is negative, $(-5.4 \pm 6.6) \times 10^{-17}$ W m$^{-2}$ nm$^{-1}$. No photospheric absorption band reaches zero flux. The regular oscillations between $650$ and $800$ nm in \autoref{fig:xp_spectrum}(a) are the familiar ringing of a truncated basis expansion, and the quoted uncertainties cover only the photon noise, not the systematic error of that reconstruction. We therefore identify no molecular bands in this spectrum and do not use it to classify the chemistry of the star. We also note that \citet{2017MNRAS.469.4949M} attribute the features they report in this spectral region for carbon-rich Miras to CN, and not to HCN, CH$_4$, CO or C$_2$H$_2$. At this resolution and at this signal-to-noise ratio, the Gaia XP spectrum suggests that IRAS\,01257+6257 is indeed very red and very cool source.
\section{Discussion}\label{discuss}
This study presents a comprehensive multi-wavelength investigation of the Mira variable IRAS 01257+6257, located in the field of the open cluster NGC\,559. The star was identified during a long-term photometric survey at Nainital aimed at studying young and intermediate-age open clusters. This star shows exceptionally large optical variability, with a $V$-band variation of about 5 mag. Our data were further combined with archival observations from ASAS-SN, Gaia, ZTF, NEOWISE, and ATLAS, providing a time baseline of more than 15 years. Long-term photometric monitoring is essential for studying Mira variables, as their pulsation periods typically span several months to several years. The combined light curves establish IRAS 01257+6257 as a long-period, high-amplitude Mira variable, with a mean pulsation period of $\approx 491$ days. Periods derived in different filters range from roughly 479 to 503 days, while the amplitude of photometric variation varies strongly with wavelength. The long-term ASAS and ZTF data further reveal a secondary modulation of about $3081.6\pm23.3$ days, giving a ratio of $P_{mod}/P_{pul} \sim 6.3$. Such a long secondary period (LSP) is commonly observed in red giant variables \citep{2017PASP..129j4502K} and believed to be associated with processes in the extended atmosphere or circumstellar environment. We also detected a hump in the rising branch of the Mira light curve, which was more prominent in long-term photometric data of ASAS and ZTF filters. This might be associated with changes in molecular opacity during the pulsation cycle. The star is found to be extremely red, with a mean Gaia ($BP-RP$) colour of about 4.54$\pm$0.04 mag having a significant variations between roughly 3.5 and 6 mag. Its infrared behaviour is particularly striking, where the difference between Gaia $BP$ and JWST/NIRCam F090W is about 6 mag, while the source becomes substantially brighter toward the mid-infrared.

The multi-band data also reveal significant wavelength-dependent phase shifts. Optical bands generally reach maximum light before the infrared bands, with the NEOWISE W1 and W2 maxima lagging the Gaia $RP$-band by approximately 74 days. These phase differences might be generated due to the extended, dynamically changing atmosphere and circumstellar environment of the Mira. The strong infrared excess also indicates substantial circumstellar dust surrounding the star. In order to understand the origin of variability in the stars, we have constructed a sequence of models in the mass range of 1 to 2.5 M$_{\odot}$ using solar chemical composition. Linear stability analysis for radial perturbations has shown that the fundamental mode associated period is consistent with the observed period. A mass range (1.52 M$_{\odot}$ to 1.63 M$_{\odot}$) is also obtained for the star by comparing the observed period range with periods from linear stability analysis. The obtained mass range may also be affected by the choice of adopted fundamental parameters such as effective temperature, luminosity and chemical composition for the pulsation models \citep[e.g.,][]{ostlie_1986}.

The spectral energy distribution, modelled in Sect.~\ref{sec:sed} with the GRAMS grid of carbon-star models, shows that the circumstellar envelope is optically thin: $\tau_{11.3} = 0.02$, and the shell reprocesses about a tenth of the stellar luminosity. The strong infrared excess apparent in the light curves therefore comes mainly from the cool photosphere itself, not from an optically thick dust shell. The implied mass-loss rate, $\dot{M} \simeq 2.5 \times 10^{-8}\,M_\odot\,{\rm yr}^{-1}$ for a gas-to-dust ratio of 200, is one to two orders of magnitude below the rates of the infrared-selected carbon stars whose photospheres are hidden at optical wavelengths. IRAS 01257+6257 is still visible at 0.47 $\mu$m and varies by almost 5 mag in $V$, which is consistent with this: a dust-enshrouded carbon star would show neither. We therefore place it among the less obscured carbon Miras, in a relatively early stage of its dust-driven mass loss.

The luminosity we derive, $\log L/L_\odot = 3.94^{+0.11}_{-0.06}$, corresponds to $M_{\rm bol} = -5.10 \pm 0.27$. This sits comfortably below the threshold at which hot bottom burning operates in intermediate-mass AGB stars, where the CN cycle converts carbon to nitrogen at the base of the convective envelope and prevents a carbon star from forming at all. The luminosity and the carbon-rich classification are therefore consistent with one another, and both point to a thermally pulsing AGB star of low to intermediate mass. Taking the core-mass--luminosity relation of \citet{Paczynski1970} at face value, this luminosity implies a core mass of about $0.64\,M_\odot$. The star would then retain only a modest envelope, as expected for an object approaching the end of its AGB evolution. The luminosity also agrees with the period--luminosity relation of \citet{feast_2006} for carbon-rich Miras, which gives $\log L/L_\odot = 3.80$ at $P \simeq 491$ d. The difference of 0.14 dex is smaller than the intrinsic scatter of roughly 0.2 dex in that relation, which was calibrated on Large Magellanic Cloud carbon Miras. 

\begin{table}[t]
\centering
\caption{Photometry used for the Gaia--2MASS Wesenheit classification of IRAS\,01257+6257. }
\vspace{2mm}
\label{tab:wesenheit}
\begin{tabular}{llll}
\hline
Band & Value (mag) & Measurement & Source \\
\hline
$BP$          & $16.377 \pm 0.206$ & mean of 62 transits, 2014--2017 & Gaia DR3 \\
$G_{\rm RP}$  & $11.679 \pm 0.092$ & mean of 62 transits, 2014--2017 & Gaia DR3 \\
$J$           & $7.697  \pm 0.018$ & single epoch, 1998-10-07        & 2MASS \\
$K_{\rm s}$   & $5.760  \pm 0.020$ & single epoch, 1998-10-07        & 2MASS \\
\hline
\end{tabular}
\end{table}

The carbon-rich classification rests on the photometric evidence. The Gaia--2MASS Wesenheit index \citep{Lebzelter2018,2025A&A...700A.187U} combines two reddening-free magnitudes, $W_{\rm RP} = G_{\rm RP} - 1.3\,(BP-RP)$ and $W_{K_{\rm s}} = K_{\rm s} - 0.686\,(J-K_{\rm s})$, whose difference $\Delta W_{\rm G2M}$ separates oxygen-rich from carbon-rich Miras. The inputs are listed in \autoref{tab:wesenheit}. The Gaia DR3 catalogue mean magnitudes give $W_{\rm RP} = 5.57$ and $W_{K_{\rm s}} = 4.43$, so that $\Delta W_{\rm G2M} = 1.14$; the mean magnitudes of our own \autoref{tab:param} give $1.17$, so the result does not depend on which set is adopted. Because the star displays strong photometric variability, the epochs of the two data sets need to be considered when comparing their magnitudes. The Gaia magnitudes represent averages over 62 transits spanning 2014--2017 and the 2MASS magnitudes come from the single epoch of 1998, October 7. The Wesenheit combination is, however, largely insensitive to pulsation phase. Writing $W_{\rm RP} = 2.3\,G_{\rm RP} - 1.3\,BP$ and taking the $BP$ and $G_{\rm RP}$ variations to be in phase with the semi-amplitudes of \autoref{tab:param} ($1.92$ and $0.90$ mag), the two terms nearly cancel and $W_{\rm RP}$ varies by only $\pm 0.43$ mag over a cycle, an order of magnitude less than $BP$ itself; $W_{K_{\rm s}}$ varies by $1.686\,a_{K_{\rm s}} - 0.686\,a_J \lesssim 0.2$ mag for typical Mira near-infrared amplitudes. Since the Gaia measurements are additionally phase-averaged, the residual uncertainty is primarily determined by the unknown pulsation phase at the time of the single-epoch 2MASS observations. We therefore adopt $\Delta W_{\rm G2M} = 1.14 \pm 0.15$, above the dividing value of 0.85 \citep{2025A&A...700A.187U}. 

Together with its extremely red colours and infrared excess, this provides further support for a carbon-rich classification. However, the reliability of this criterion varies among Mira variables and is particularly limited for stars with properties similar to those of our target. We took the \texttt{is\_cstar} classification of the DR3 long-period-variable catalogue \citep{Lebzelter2023} as a reference and examined how often the cut at $\Delta W_{\rm G2M} = 0.85$ gives the same answer. For bluer Miras away from the Galactic plane, it agrees for more than $95$\% of the stars, but for those as red as IRAS\,01257+6257 and at similarly low Galactic latitude, it agrees for only $75$\% of them. This reduced reliability is primarily attributable to interstellar reddening, which can shift heavily obscured oxygen-rich Miras into the same region of the diagram occupied by carbon-rich stars.
\section{Summary}\label{summary}
Based on our long-term, multi-band photometric study, complemented by low-resolution spectroscopic observations of the Mira variable IRAS 01257+6257, located in the field of the open cluster NGC\,559, we summarize the main findings of this study as follows:
\begin{enumerate}
\item By combining more than three years of photometric observations from the Nainital survey with archival optical-to-mid-infrared data acquired over a period of 15 years, we find strong pulsational variability with a mean pulsation period of $\sim491$ days and a maximum peak-to-peak variation of up to 4.86 mag in the $V$ band.

\item We find that the maxima of the optical light curves precede those of the infrared light curves, a phase difference attributed to wavelength-dependent opacity in the stellar atmosphere.

\item The infrared photometric analysis reveals a substantial infrared excess in IRAS 01257+6257, which is attributed to circumstellar dust shells. This excess, together with the strong suppression of short-wavelength emission, may also reflect the effects of its carbon-rich atmospheric composition.

\item A long-term secondary modulation with a mean period of $3081.6\pm23.3$ days is tentatively detected, yielding a period ratio of $P_{\rm mod}/P_{\rm pul}\sim6.3$. A characteristic hump on the rising branch of the ASAS and ZTF light curves suggests complex variations in atmospheric opacity during the pulsation cycle.

\item Linear stability analysis indicates that the star pulsates primarily in the fundamental mode, with observed periods ranging from 479 to 503 days across photometric bands implying a model-dependent mass of $1.57 \pm 0.05\,M_{\odot}$.

\item Fitting the 0.47–22 µm spectral energy distribution with the GRAMS carbon-star grid gives $T_{\rm eff} = 3000^{+160}_{-240}$ K, $\log L/L_\odot = 3.94^{+0.11}_{-0.06}$ and $R_\star = 344^{+115}_{-56}\,R_\odot = 1.60$ au. The circumstellar shell is optically thin, $\tau_{11.3} = 0.02$, reprocessing about 10\% of the stellar luminosity, and the mass-loss rate of order $\dot{M} \simeq 2.5 \times 10^{-8}\,M_\odot\,{\rm yr}^{-1}$.

\item The low-resolution Gaia XP spectrum is consistent with a very red, cool Mira variable. Comparison with Miras of known chemistry and with COMARCS model atmospheres shows that the two dips near 780–810 and 940–970 nm are reproduced by neither chemistry and carry no information on the composition of the atmosphere. The carbon-rich classification instead relies on infrared properties and the Gaia–2MASS Wesenheit index.
\end{enumerate}
%
\section*{Author contributions}
YJ: writing original draft, conceptualization, methodology; PKN: Spectral and SED analysis; JRA: Photometric data analysis and validation; APY: Linear stability analysis
\section*{Acknowledgments}
This publication makes use of data products from the Two Micron All Sky Survey (2MASS), which is a joint project of the University of Massachusetts and the Infrared Processing and Analysis Center/California Institute of Technology, funded by the National Aeronautics and Space Administration (NASA) and the National Science Foundation (NSF). This research is also based on observations with AKARI, a JAXA project with the participation of ESA, as well as archival data from the Infrared Astronomical Satellite (IRAS) and the Near-Earth Object Wide-field Infrared Survey Explorer (NEOWISE), which is a project of the Jet Propulsion Laboratory/California Institute of Technology funded by the Planetary Science Division of NASA. These datasets were accessed via the NASA/IPAC Infrared Science Archive (IRSA), which is funded by NASA and operated by the California Institute of Technology. This work has made use of data from the European Space Agency (ESA) mission Gaia (https://www.cosmos.esa.int/gaia), processed by the Gaia Data Processing and Analysis Consortium (DPAC, https://www.cosmos.esa.int/web/gaia/dpac/consortium); funding for the DPAC has been provided by national institutions, in particular the institutions participating in the Gaia Multilateral Agreement. Based on observations obtained with the Samuel Oschin Telescope 48-inch and the 60-inch Telescope at the Palomar Observatory as part of the Zwicky Transient Facility (ZTF) project; ZTF is supported by the NSF under Grants No. AST-1440341 and AST-2034437 and a collaboration including current partners Caltech, IPAC, the Weizmann Institute of Science, the Oskar Klein Center at Stockholm University, the University of Maryland, Deutsches Elektronen-Synchrotron and Humboldt University, the TANGO Consortium of Taiwan, the University of Wisconsin at Milwaukee, Trinity College Dublin, Lawrence Livermore National Laboratories, IN2P3, University of Warwick, Ruhr University Bochum, Northwestern University and former partners the University of Washington, Los Alamos National Laboratories, and Lawrence Berkeley National Laboratories, with operations conducted by COO, IPAC, and UW. We acknowledge the All-Sky Automated Survey for Supernovae (ASAS-SN), which is funded by the Gordon and Betty Moore Foundation through grant GBMF5490 to the Ohio State University, and the NSF through grant AST-1515927. This work has also made use of data from the Asteroid Terrestrial-impact Last Alert System (ATLAS) project, which is primarily funded to search for near-Earth asteroids through NASA grants NN12AR55G, 80NSSC18K0284, and 80NSSC18K1575; byproducts of the NEO search include images and catalogs from the survey area. Finally, this research has made use of the SIMBAD database, operated at CDS, Strasbourg, France. This work was supported by the National Academy of Sciences Summer Internship Programme, Bengaluru, India.
\bibliographystyle{Frontiers-Harvard}
\bibliography{main}
\end{document}